\documentclass[10pt,twoside]{article}

\usepackage[a4paper,top=2.3cm,bottom=2.4cm,left=2.2cm,right=2.2cm,
            columnsep=0.7cm,headsep=0.5cm]{geometry}

\usepackage[T1]{fontenc}
\usepackage[utf8]{inputenc}
\usepackage{textcomp}
\usepackage{mathptmx}                 
\usepackage[scaled=0.90]{helvet}      
\usepackage{microtype}

\usepackage{amsmath,amssymb}
\usepackage{graphicx}
\usepackage{xcolor}
\usepackage{booktabs}
\usepackage{array}
\usepackage{multirow}
\usepackage{colortbl}
\usepackage{threeparttable}
\usepackage{longtable}                
\usepackage{pdflscape}                
\usepackage{siunitx}
\usepackage{enumitem}
\usepackage{caption}
\usepackage{subcaption}
\usepackage{titlesec}
\usepackage{authblk}
\usepackage{fancyhdr}
\usepackage[hidelinks,colorlinks=true,linkcolor=accentblue,
            citecolor=accentblue,urlcolor=accentblue]{hyperref}
\usepackage{tcolorbox}
\tcbuselibrary{skins,breakable}

\usepackage{tikz}
\usepackage{pgfplots}
\pgfplotsset{compat=1.18}
\usetikzlibrary{positioning,arrows.meta,calc,shapes.geometric,
                shapes.misc,backgrounds,fit,decorations.pathreplacing,
                patterns,shadows.blur,matrix}
\usepgfplotslibrary{groupplots}

\definecolor{accentblue}{HTML}{1A4E8A}
\definecolor{accentteal}{HTML}{2C8C8C}
\definecolor{accentred}{HTML}{B23A48}
\definecolor{accentamber}{HTML}{D08C2A}
\definecolor{accentgreen}{HTML}{3F8F5B}
\definecolor{accentgray}{HTML}{5C6670}
\definecolor{lightgray}{HTML}{EEF1F4}
\definecolor{midgray}{HTML}{C7CED4}
\definecolor{panelblue}{HTML}{EAF0F7}
\definecolor{movesenseamber}{HTML}{FBF1D8}
\definecolor{rulegray}{HTML}{9AA4AD}

\titleformat{\section}
  {\sffamily\bfseries\large\color{accentblue}}{\thesection}{0.6em}{}
\titleformat{\subsection}
  {\sffamily\bfseries\normalsize\color{accentblue!85!black}}{\thesubsection}{0.6em}{}
\titleformat{\subsubsection}
  {\sffamily\bfseries\small\color{black}}{\thesubsubsection}{0.6em}{}
\titlespacing*{\section}{0pt}{1.4ex plus .3ex}{0.7ex}
\titlespacing*{\subsection}{0pt}{1.1ex plus .2ex}{0.5ex}

\usepackage[numbers,sort&compress,super,comma]{natbib}
\newtcolorbox{keypoints}{
  enhanced, breakable, colback=panelblue, colframe=accentblue,
  boxrule=0.4pt, arc=2pt, left=8pt,right=8pt,top=6pt,bottom=6pt,
  fonttitle=\sffamily\bfseries\color{white},
  coltitle=white, colbacktitle=accentblue,
  title=Key points}

\newtcolorbox{takebox}[1]{
  enhanced, breakable, colback=lightgray, colframe=accentgray,
  boxrule=0.4pt, arc=2pt, left=7pt,right=7pt,top=5pt,bottom=5pt,
  fonttitle=\sffamily\bfseries\small\color{white},
  coltitle=white, colbacktitle=accentgray, title={#1}}

\let\origkappa\kappa
\renewcommand{\kappa}{\ensuremath{\origkappa}}
\newcommand{\degree}{\ensuremath{^{\circ}}}

\newcommand{\NA}{NA}                   
\newcommand{\absonly}{\newline(abstract only)}
\newcommand{\grp}[1]{\multicolumn{6}{@{}l}{\sffamily\bfseries\color{accentblue}#1}\\*[1pt]}
\newcolumntype{L}[1]{>{\raggedright\arraybackslash}p{#1}}

\begin{document}
\emergencystretch=1.5em

\twocolumn[
\begin{@twocolumnfalse}
\vspace*{0.15cm}
{\sffamily\footnotesize\color{accentblue}\textbf{REVIEW}\hfill
 Digital cardiology \textbullet\ Electrocardiography \textbullet\ Wearable sensors}

\vspace{4pt}
{\color{rulegray}\hrule height 1.2pt}
\vspace{10pt}

{\sffamily\bfseries\fontsize{19}{22}\selectfont\color{black}
From reference standard to wrist and chest: the diagnostic
equivalence of modified-lead, derived, and wearable
electrocardiography}

\vspace{8pt}
{\sffamily\large\color{accentgray}
A review of equivalence in rhythm monitoring and morphological diagnosis}

\vspace{8pt}
{\sffamily\small
Chaymaa Abbas (\href{mailto:cwa07@mail.aub.edu}{cwa07@mail.aub.edu}) and
Mariette Awad\textsuperscript{*}
(\href{mailto:mariette.awad@aub.edu.lb}{mariette.awad@aub.edu.lb})\par
American University of Beirut, Beirut, Lebanon\par
\textsuperscript{*}Corresponding author\par}

\vspace{12pt}
{\small\itshape
This review examines six decades of validation studies comparing
standard 12-lead electrocardiography with torso-relocated limb leads,
reduced-electrode systems, reconstructed 12-lead recordings, including
those generated by artificial intelligence, and consumer- and
medical-grade wearables. We distinguish between two questions: how
accurately these systems capture cardiac rhythm and how faithfully they
preserve diagnostic morphology. Although contemporary wearables have
shown considerable accuracy in rhythm assessment, their ability to
reproduce the morphological information of a standard 12-lead ECG
remains much less established.}

\vspace{10pt}
{\color{rulegray}\hrule height 0.5pt}
\vspace{14pt}
\end{@twocolumnfalse}
]

\thispagestyle{fancy}

\begin{keypoints}
\small
\begin{itemize}[leftmargin=1.1em,itemsep=2pt,topsep=1pt]
\item The standard 12-lead electrocardiogram (ECG) records cardiac
  electrical activity using ten electrodes placed at defined anatomical
  sites. Its diagnostic value depends on the spatial information that
  this configuration provides.
\item Alternatives such as torso-relocated electrodes, reduced-electrode
  systems and single-lead wearables improve convenience at the expense
  of spatial sampling. The clinical implications depend on the intended
  diagnostic task.
\item Equivalence encompasses waveform fidelity, feature preservation,
  morphological agreement, diagnostic concordance and diagnostic
  substitution. Wearable studies generally address only a subset of
  these outcomes.
\item Torso placement of the limb electrodes systematically alters the QRS
  axis and may introduce or obscure myocardial infarction criteria, showing that even
  a ten-electrode recording can differ diagnostically from the reference
  when electrode positions change.
\item EASI, linear reconstruction and deep learning can recover some of
  the spatial information lost through lead reduction. Single-lead
  wearables, however, have been validated primarily for atrial fibrillation
  detection, with limited evidence for ischaemia and morphology.
\item Of the nine studies using Movesense-platform sensors identified in
  this review, none compares full waveform morphology with a simultaneously
  recorded standard 12-lead ECG.
\end{itemize}
\end{keypoints}

\vspace{6pt}

\section{Introduction}

For more than a century, electrocardiography has been a central tool in
cardiac assessment. The standard 12-lead ECG, developed from Einthoven's
limb leads and Wilson's precordial leads, remains the reference
configuration\cite{Kligfield2007}. Its ten electrodes record cardiac
electrical activity from a defined set of spatial perspectives, allowing
clinicians to assess acute coronary syndromes, conduction disorders,
chamber enlargement and a wide range of arrhythmias. The same electrode
configuration that gives the ECG its diagnostic value also limits its
practical use. Conventional acquisition generally requires trained
personnel and a relatively motionless patient, making it poorly suited to
continuous, unsupervised monitoring in everyday life.

The demand for ECG monitoring outside controlled clinical settings has
led to several alternative acquisition strategies over the past six
decades, with further development driven by consumer electronics in
recent years. One approach relocates limb electrodes to the torso to
facilitate recording during exercise or ambulation, as in the
Mason--Likar (ML) configuration\cite{Mason1966}. Another reduces the
number of electrodes and mathematically derives the missing leads, as in
the five-electrode EASI system developed by Dower and
colleagues\cite{Dower1988}. A third reconstructs a synthetic 12-lead ECG
from a small number of recorded leads using linear transformations or
deep neural networks\cite{Nelwan2004,Mason2024}. Finally, single-lead
systems record a bipolar signal through a smartwatch, handheld device,
adhesive patch or chest belt\cite{Pepplinkhuizen2022,Nault2019,Hartikainen2019}.

Although these developments are often described in terms of
miniaturisation and accessibility (Table~\ref{tab:taxonomy}), they also
involve a trade-off between spatial sampling and ease of acquisition. A
chest-worn device recording a single vector continuously for two weeks
provides substantially more temporal information than a ten-second
12-lead ECG, but captures considerably less spatial information. The
clinical significance of this difference depends on the diagnostic task.
A single well-positioned lead is generally sufficient for detecting
atrial fibrillation (AF), whereas localising an inferior myocardial
infarction (MI) or characterising a wide-complex tachycardia generally
requires information from several leads.

This review examines the published evidence on the accuracy, agreement
and diagnostic equivalence of modified, reduced, derived and wearable ECG
systems relative to the standard 12-lead ECG, with particular attention
to chest-belt monitors such as Movesense. The search and
selection methods are described in Section~\ref{sec:methods}. We then
define a framework for interpreting equivalence
(Section~\ref{sec:framework}) and apply it to the available technologies. A recurring finding is that
strong evidence for rhythm classification, particularly AF detection,
is sometimes interpreted as evidence of broader diagnostic
interchangeability, even though agreement in waveform morphology and
clinical interpretation has not been established to the same extent.

Previous reviews have addressed parts of this field. A scoping review of
remote and wearable ECG devices covered handheld, patch and smartwatch
recorders and concluded that they are useful mainly for rhythm
detection\cite{Bouzid2022}. A review of reduced-lead synthesis covered
derived 12-lead systems\cite{Tomasic2014}, and recent systematic reviews
have summarised AF detection accuracy\cite{Singeap2025,Sibomana2025}. A
second scoping review covered 12 studies of chest belts, wristbands,
adhesive strips and textile garments and assessed their accuracy and
signal quality\cite{Dahiya2024}. Neither scoping review covers
Mason--Likar placement, EASI or AI reconstruction. The present Review
does not propose a new method. Its contribution is a task-by-task
comparison of the agreement reported for torso-relocated, derived,
reconstructed and wearable systems (Section~\ref{sec:appraisal}),
together with a case study of which endpoints have been validated for one
sensor platform.

\section{Search strategy and study selection}
\label{sec:methods}

This Review is a narrative synthesis supported by a structured
literature search. It was not designed or reported as a systematic
review.

\subsection{Sources and search terms}
One reviewer conducted the main search in PubMed (MEDLINE). A second
reviewer searched Web of Science, IEEE Xplore and two publisher platforms
(ScienceDirect and Oxford Academic) as supplementary sources. The search
was last run in June 2026. No limit on publication year or language was applied. Reports from the
last 10 to 15 years were given priority and older landmark studies were
added by citation chasing, so the included reports date from 1966 to
2026. All of them are in English. The following terms were used in ad hoc
combinations: ``Mason--Likar'', ``modified limb lead'',
``EASI lead'', ``derived 12-lead ECG'', ``reconstructed 12-lead'',
``reduced-lead ECG'', ``torso electrode placement'', ``Holter lead
configuration'', ``ambulatory ECG validation'', ``wearable ECG'',
``single-lead ECG'', ``chest-belt ECG'', ``Movesense'', ``KardiaMobile''
and ``pseudo-12-lead''. The individual queries and the numbers of records
they returned were not retained, so the search cannot be reproduced
exactly. Reference lists of included articles
were screened to identify foundational older studies.

Nine further reports were added in December 2026, after pre-submission
review of the manuscript drew attention to
them\cite{Bouzid2022,Saghir2020,Mannhart2022,vanderZande2023,Spaccarotella2020,Dahiya2024,Barletta2026,BuelgaSuarez2026,Alimbayeva2026}.
The June 2026 search had not retrieved them, and at least two were
published after it was last run. They are therefore additions to that
search, not results of it, and are counted separately below.

\subsection{Eligibility and selection}
Eligible reports were original validation or agreement studies,
comparative diagnostic accuracy studies and systematic reviews comparing
a modified-lead, derived, reconstructed or wearable ECG system with the
standard 12-lead ECG.
A second criterion applied to single-lead wearables,
including the Movesense platform: reports validated against a multi-lead
Holter recording or another reference method were also eligible, and the
reference used is reported for each. This second criterion was
deliberate. The Movesense case study was meant to map every reference
against which the platform has been validated, and so to show whether any
of the retained reports compares morphology with a 12-lead ECG. Restricting it to
12-lead comparators would have left one study\cite{Rogers2022a}.
Holter-referenced studies of other single-lead wearables were kept as the
closest evidence on arrhythmias other than
AF\cite{Kwon2021,Nault2019,Murali2020}.

Exclusions are described as they stand in the included set. It contains
no primary validation studies of photoplethysmography-only devices, no
single case reports, no theses or conference abstracts and no reports in
languages other than English. Photoplethysmography enters only through a
meta-analysis that compares it with ECG patches\cite{Sibomana2025} and a
screening study cited for context\cite{Perez2019}. One case
series\cite{Murali2020} and one full conference proceedings
paper\cite{SjorsDahlman2025} were included.
Each reviewer screened the titles, abstracts and full texts retrieved
from their own sources, so each record was screened by one reviewer and
not independently by both.
The numbers of records screened and excluded were not retained either, so
no flow diagram can be given. The Review cites 55
sources: 42 from the June 2026 search and citation chasing, nine reports
added in December 2026, two entries from the manufacturer's list that are
cited only as not included, one statistical
reference\cite{LandisKoch1977} and one survey of reconfigurable computing
cited for context in Section~\ref{sec:movesense}.

\subsection{Identification of Movesense studies}
Movesense studies were identified through the database search, using the
term ``Movesense'', and through the manufacturer's list of selected
academic publications (\url{www.movesense.com/publications}; accessed
in June 2026). No formal inclusion rule was set for the case study in
Section~\ref{sec:movesense}. Studies were selected for their relevance to
the authors' research on the Movesense platform and artificial
intelligence in health care. In each of the nine reports retained, a
sensor on the Movesense platform was the index device and its output was
compared with a reference method (Table~\ref{tab:movesense}). Four
further entries under the list's ECG and heart-rate headings were
screened in December 2026 and not included: a perspective article that
validates no device\cite{Gronwald2020}, a study of an infant wearable
that records movement and has no ECG endpoint\cite{deSena2024}, a
conference abstract and a master's thesis. Because the
list is a selection maintained by the manufacturer, the case study may
not capture all published Movesense validation work.

\subsection{Appraisal of study quality}
No formal risk-of-bias instrument was applied. Each study was instead
considered for its reference method, whether recordings were
simultaneous, the population and recording conditions, and commercial
involvement. These features are discussed in
Section~\ref{sec:appraisal}. Table~\ref{tab:extraction} in
Appendix~\ref{app:extraction} gives the
population, index system, reference method, recording conditions,
reported results and stated limitations of each primary study that
supports the evidence map. Nine of its 28 rows rest on the published
abstract alone and are marked. Statements in this Review that no study
was identified, or that something has not been validated, refer to the
included studies only. They do not exclude studies that the search did
not retrieve.

\section{A framework for diagnostic equivalence}
\label{sec:framework}

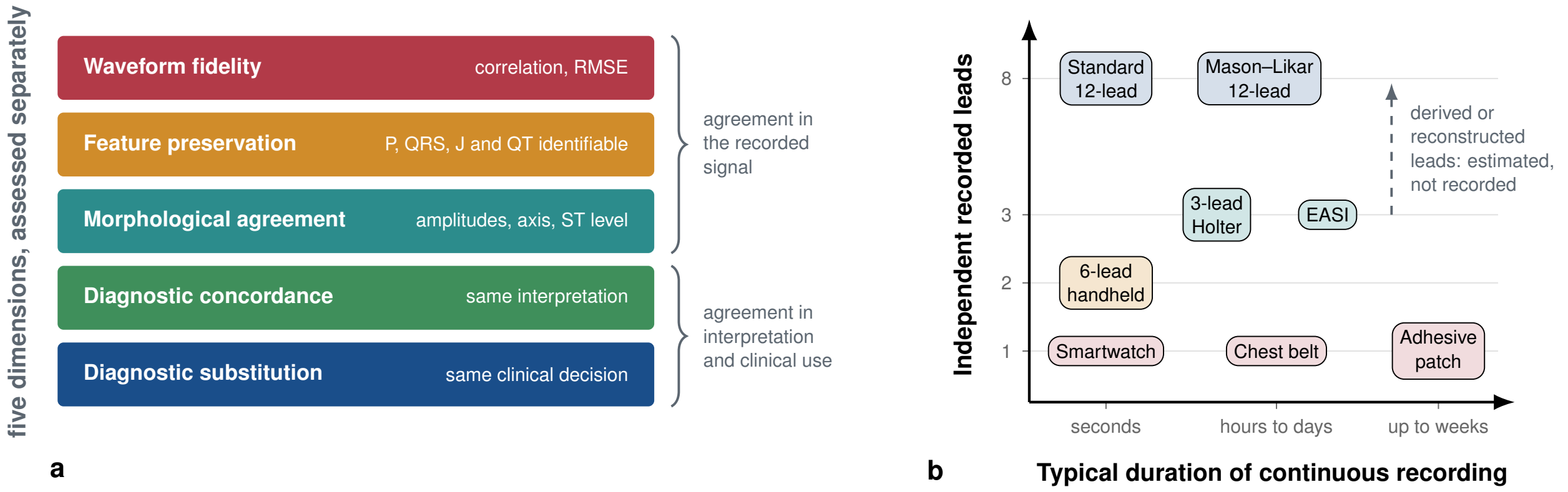
\begin{figure*}[t]
\centering
\resizebox{\textwidth}{!}{%
\begin{tikzpicture}[font=\sffamily]
\definecolor{tA}{HTML}{B23A48}
\definecolor{tB}{HTML}{D08C2A}
\definecolor{tC}{HTML}{2C8C8C}
\definecolor{tD}{HTML}{3F8F5B}
\definecolor{tE}{HTML}{1A4E8A}
\foreach \i/\col/\lab/\desc in {
  0/tA/Waveform fidelity/{correlation, RMSE},
  1/tB/Feature preservation/{P, QRS, J and QT identifiable},
  2/tC/Morphological agreement/{amplitudes, axis, ST level},
  3/tD/Diagnostic concordance/{same interpretation},
  4/tE/Diagnostic substitution/{same clinical decision}}{
  \pgfmathsetmacro{\yt}{4.35-0.9*\i}
  \path[fill=\col,rounded corners=2pt] (0,\yt-0.75) rectangle (7.0,\yt);
  \node[white,font=\sffamily\bfseries\footnotesize,anchor=west] at (0.18,\yt-0.375) {\lab};
  \node[white,font=\sffamily\scriptsize,anchor=east] at (6.82,\yt-0.375) {\desc};
}
\node[rotate=90,font=\sffamily\small\bfseries\color{accentgray}] at (-0.45,2.17)
   {five dimensions, assessed separately};
\draw[decorate,decoration={brace,amplitude=5pt},accentgray,line width=0.8pt]
   (7.2,4.35) -- (7.2,1.8) node[midway,right=7pt,align=left,font=\sffamily\scriptsize\color{accentgray}]
   {agreement in\\ the recorded\\ signal};
\draw[decorate,decoration={brace,amplitude=5pt},accentgray,line width=0.8pt]
   (7.2,1.65) -- (7.2,0.0) node[midway,right=7pt,align=left,font=\sffamily\scriptsize\color{accentgray}]
   {agreement in\\ interpretation\\ and clinical use};

\begin{scope}[xshift=11.4cm,yshift=0.05cm]
  \tikzset{sys/.style={draw,rounded corners,inner sep=2.5pt,align=center,
                       font=\sffamily\scriptsize,fill=#1}}
  \foreach \y/\t in {0.6/1,1.4/2,2.2/3,3.8/8}{
    \draw[black!12] (0,\y) -- (5.5,\y);
    \draw[black!60] (0,\y) -- (-0.08,\y) node[left,font=\sffamily\scriptsize] {\t};
  }
  \foreach \x/\t in {0.9/{seconds},2.9/{hours to days},4.8/{up to weeks}}{
    \draw[black!60] (\x,0) -- (\x,-0.08) node[below,font=\sffamily\scriptsize] {\t};
  }
  \draw[-{Latex[length=2.5mm]},line width=0.9pt] (0,0) -- (5.7,0);
  \draw[-{Latex[length=2.5mm]},line width=0.9pt] (0,0) -- (0,4.5);
  \node[font=\sffamily\small\bfseries] at (2.85,-0.85) {Typical duration of continuous recording};
  \node[font=\sffamily\small\bfseries,rotate=90] at (-0.75,2.2) {Independent recorded leads};
  \node[sys=tE!18] at (0.9,3.8) {Standard\\ 12-lead};
  \node[sys=tE!18] at (2.7,3.8) {Mason--Likar\\ 12-lead};
  \node[sys=tC!22] at (2.2,2.2) {3-lead\\ Holter};
  \node[sys=tC!22] at (3.5,2.2) {EASI};
  \node[sys=tB!22] at (0.9,1.4) {6-lead\\ handheld};
  \node[sys=tA!18] at (0.9,0.6) {Smartwatch};
  \node[sys=tA!18] at (2.9,0.6) {Chest belt};
  \node[sys=tA!18] at (4.8,0.6) {Adhesive\\ patch};
  \draw[-{Latex[length=2mm]},dashed,accentgray,line width=0.8pt] (4.25,2.2) -- (4.25,3.75);
  \node[accentgray,font=\sffamily\scriptsize,align=left,anchor=west] at (4.35,2.98)
     {derived or\\ reconstructed\\ leads: estimated,\\ not recorded};
\end{scope}
\node[font=\sffamily\bfseries] at (0,-0.75) {a};
\node[font=\sffamily\bfseries] at (10.3,-0.75) {b};
\end{tikzpicture}%
}
\caption{Dimensions of ECG equivalence and coverage of acquisition
strategies. (a) Five dimensions on which an alternative ECG can agree
with the reference. They are assessed separately: agreement on one does
not establish agreement on another. (b) Spatial and temporal coverage,
shown as the number of independent recorded leads against the typical
duration of a continuous recording. Positions are schematic and both
axes are ordinal. Derivation and reconstruction estimate leads that are
not recorded, so they do not move a system up the vertical axis.}
\label{fig:framework}
\end{figure*}

Alternative ECG systems are frequently described as equivalent,
comparable, non-inferior or accurate relative to the standard 12-lead
ECG. However, these terms are difficult to compare across studies because
the endpoints differ in their clinical significance and methodological
requirements. We distinguish five dimensions on which these claims can be assessed,
from agreement in the recorded signal to the ability to replace the
reference ECG in clinical practice (Fig.~\ref{fig:framework}a). The
dimensions are assessed separately and do not form a strict hierarchy.

The first dimension, waveform fidelity, concerns the similarity between a
recorded or derived signal and its reference, commonly measured using
correlation or root-mean-square error. High correlation alone is
insufficient to establish diagnostic agreement because it is influenced
strongly by the prominent QRS complex and may be relatively insensitive
to smaller P-wave and ST-segment features. Feature preservation, the
second dimension, assesses whether fiducial points and intervals such as
P-wave onset, QRS duration, the J point and the QT interval can be
identified reliably. The third dimension, morphological agreement, evaluates
whether amplitudes, frontal-plane axes and ST-segment levels correspond
to those of the reference, and is particularly sensitive to changes in
electrode placement. Diagnostic concordance, the fourth dimension, concerns
whether clinicians or algorithms reach the same interpretation from both
recordings. The fifth dimension, diagnostic substitution, assesses whether the
alternative system can replace the standard ECG in a clinical workflow
without changing patient management.

Agreement on one dimension does not establish agreement on another, in
either direction. A rhythm classifier can reach the same interpretation
of AF as the reference although amplitudes and axes differ, and a signal
can correlate closely with its reference while a diagnostically decisive
feature is lost. A single-lead patch may reproduce a lead-II-like signal and
its fiducial points accurately, while providing no direct information
about anterior or lateral morphology. Similarly, a linear reconstruction
may reproduce resting morphology but become less reliable during dynamic
ST-segment changes associated with acute ischaemia. Equivalence claims
must therefore be interpreted in light of both the endpoint evaluated and
the physiological conditions under which validation was performed.

A complementary distinction is that between temporal information, which
primarily supports rhythm assessment, and spatial information, which
supports morphological assessment. In this Review, temporal coverage means
the duration of continuous recording and spatial coverage means the
number of independent recorded leads (Fig.~\ref{fig:framework}b). Rhythm diagnosis relies on the timing
and regularity of cardiac depolarisation and, in AF, on the presence or
absence of organised atrial activity. Much of this information can be
obtained from a single vector that captures the QRS complex and, where
possible, the P wave. In contrast, many morphological diagnoses depend
on how cardiac electrical activity projects across multiple spatial
axes. The difference in performance between single-lead devices for AF
detection and regional ischaemia assessment therefore reflects more than
signal quality. A single-lead recording provides one independent lead, compared with
eight in the standard 12-lead ECG. Those eight are algebraically
independent signals and should not be confused with the three components
of the equivalent cardiac dipole.
Derived systems such as EASI record three quasi-orthogonal leads to
capture that dipole and synthesise the remaining leads from it, so
content that the dipole model does not represent is not
recovered\cite{Tomasic2014}. This distinction helps explain the variation in diagnostic
performance across the studies discussed below.

\begin{takebox}{Defining the terms}
\small\setlength{\parskip}{2pt}
Waveform fidelity: agreement in raw signal shape, assessed using
correlation or RMSE.\\
Morphological agreement: agreement in amplitudes, frontal-plane axis and
ST-segment level.\\
Diagnostic concordance: agreement between clinical or algorithmic
interpretations of the recordings.\\
Diagnostic substitution: the ability to replace the 12-lead ECG without
altering clinical management. No single-lead wearable system identified
in this review has been validated at this level for morphological
diagnosis.
\end{takebox}

\section{Variability in the reference standard}

The 12-lead ECG is used here as the reference comparator for
electrocardiographic criteria. It is not a definitive ground truth for
cardiac disease: for chamber enlargement or infarction, imaging and
biomarkers provide the clinical reference, and some validation studies
have used them\cite{Drew1999}. Some variability is also inherent in the
acquisition of the reference itself. Electrode placement,
particularly for precordial leads, can differ between recordings, and
routine acquisition by clinical staff introduces further variation that
has been quantified in previous studies\cite{Sejersten2007}. This has two
implications for comparisons with alternative systems. First, differences
from an ideal 12-lead recording need to be considered alongside the
variability observed between conventional recordings. For example,
Sejersten and colleagues\cite{Sejersten2007} reported comparable diagnostic
performance between an EASI-derived ECG and a Mason--Likar ECG acquired
under realistic clinical conditions. Second, discrepancies may reflect
variability in the reference rather than shortcomings of the alternative
system alone. Simultaneous recording of both systems in the same patient
is therefore preferable because it minimises the influence of
beat-to-beat physiological variation and helps isolate differences arising
from the lead configuration itself. Many wearable validation studies do
not meet this design criterion.

\section{Torso-relocated limb leads: the Mason--Likar configuration}
\label{sec:ml}

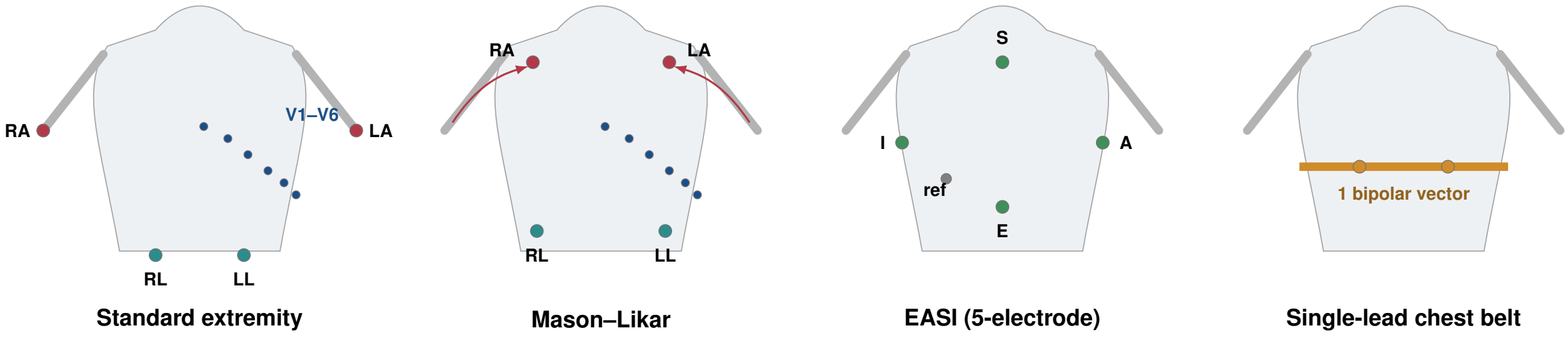
\begin{figure*}[t]
\centering
\resizebox{\textwidth}{!}{%
\begin{tikzpicture}[font=\sffamily,scale=1.0]
\tikzset{
  elec/.style={circle,fill=#1,draw=black!55,line width=0.3pt,inner sep=1.6pt},
  elabel/.style={font=\sffamily\scriptsize\bfseries},
}
\newcommand{\torso}[2]{
\begin{scope}[xshift=#1]
  \fill[lightgray] (-1.0,0) .. controls (-1.25,1.4) and (-1.5,2.0) .. (-1.15,2.55)
     -- (-0.55,2.75) .. controls (-0.2,3.15) and (0.2,3.15) .. (0.55,2.75)
     -- (1.15,2.55) .. controls (1.5,2.0) and (1.25,1.4) .. (1.0,0) -- cycle;
  \draw[black!35,line width=0.4pt] (-1.0,0) .. controls (-1.25,1.4) and (-1.5,2.0) .. (-1.15,2.55)
     -- (-0.55,2.75) .. controls (-0.2,3.15) and (0.2,3.15) .. (0.55,2.75)
     -- (1.15,2.55) .. controls (1.5,2.0) and (1.25,1.4) .. (1.0,0) -- cycle;
  \draw[black!30,line width=3pt,line cap=round] (-1.2,2.45) -- (-1.95,1.5);
  \draw[black!30,line width=3pt,line cap=round] (1.2,2.45) -- (1.95,1.5);
  \node[font=\sffamily\bfseries\small] at (0,-0.85) {#2};
\end{scope}}
\torso{0cm}{Standard extremity}
\node[elec=accentred]  at (-1.95,1.5){}; \node[elabel,left=1pt] at (-1.95,1.5){RA};
\node[elec=accentred]  at ( 1.95,1.5){}; \node[elabel,right=1pt] at (1.95,1.5){LA};
\node[elec=accentteal] at (-0.55,-0.05){}; \node[elabel,below=0pt] at (-0.55,-0.15){RL};
\node[elec=accentteal] at ( 0.55,-0.05){}; \node[elabel,below=0pt] at (0.55,-0.15){LL};
\foreach \x/\y in {0.05/1.55,0.35/1.4,0.6/1.2,0.85/1.0,1.05/0.85,1.2/0.7}{\node[elec=accentblue,inner sep=1pt] at (\x,\y){};}
\node[elabel,accentblue] at (1.4,1.7){V1--V6};
\torso{5.0cm}{Mason--Likar}
\begin{scope}[xshift=5.0cm]
  \node[elec=accentred] at (-0.85,2.35){}; \node[elabel,left=0pt] at (-0.95,2.5){RA};
  \node[elec=accentred] at ( 0.85,2.35){}; \node[elabel,right=0pt] at (0.95,2.5){LA};
  \node[elec=accentteal] at (-0.8,0.25){}; \node[elabel,below=0pt] at (-0.8,0.15){RL};
  \node[elec=accentteal] at ( 0.8,0.25){}; \node[elabel,below=0pt] at (0.8,0.15){LL};
  \foreach \x/\y in {0.05/1.55,0.35/1.4,0.6/1.2,0.85/1.0,1.05/0.85,1.2/0.7}{\node[elec=accentblue,inner sep=1pt] at (\x,\y){};}
  \draw[-{Latex[length=1.6mm]},accentred,line width=0.7pt] (-1.85,1.6) to[bend left=20] (-0.9,2.3);
  \draw[-{Latex[length=1.6mm]},accentred,line width=0.7pt] (1.85,1.6) to[bend right=20] (0.9,2.3);
\end{scope}
\torso{10.0cm}{EASI (5-electrode)}
\begin{scope}[xshift=10.0cm]
  \node[elec=accentgreen] at (0,2.35){};   \node[elabel,above=0pt] at (0,2.45){S};
  \node[elec=accentgreen] at (0,0.55){};   \node[elabel,below=0pt] at (0,0.45){E};
  \node[elec=accentgreen] at (1.25,1.35){};\node[elabel,right=1pt] at (1.3,1.35){A};
  \node[elec=accentgreen] at (-1.25,1.35){};\node[elabel,left=1pt] at (-1.3,1.35){I};
  \node[elec=black!50,inner sep=1.3pt] at (-0.7,0.9){}; \node[elabel,below left=-1pt] at (-0.6,0.95){ref};
\end{scope}
\torso{15.0cm}{Single-lead chest belt}
\begin{scope}[xshift=15.0cm]
  \draw[accentamber,line width=3pt] (-1.3,1.05) -- (1.3,1.05);
  \node[elec=accentamber] at (-0.55,1.05){};
  \node[elec=accentamber] at ( 0.55,1.05){};
  \node[elabel,accentamber!70!black] at (0,0.7){1 bipolar vector};
\end{scope}
\end{tikzpicture}%
}
\caption{Electrode configurations and spatial sampling. Schematic only:
electrode positions are indicative and not anatomically exact. (a) The standard
12-lead ECG uses four limb electrodes (RA, LA, RL, LL) and six
precordial electrodes (V1--V6). (b) Mason--Likar placement relocates the
limb electrodes to the torso while retaining all ten electrodes.
(c) EASI uses four active electrodes and a reference to derive a
12-lead recording. (d) A chest belt records one trans-thoracic bipolar
vector. Reduced spatial coverage limits morphological assessment but
facilitates continuous rhythm monitoring.}
\label{fig:topology}
\end{figure*}

Introduced in 1966 to facilitate ECG recording during exercise, the
Mason--Likar modification relocates the arm electrodes to the
infraclavicular fossae and the leg electrodes to the iliac fossae while
retaining the conventional precordial positions\cite{Mason1966}
(Fig.~\ref{fig:topology}). It is widely used in exercise testing,
telemetry, ambulance and Holter monitoring, and provides an important
precedent for wearable systems that position limb-equivalent electrodes
on the torso. Because the configuration retains all ten electrodes, it
allows the effects of changing electrode placement to be examined
without simultaneously reducing the electrode count.

Mason and Likar initially described the modified tracings as closely
resembling those obtained with extremity electrodes, although their
assessment was qualitative\cite{Mason1966}. Subsequent studies identified
consistent differences in morphology. Torso placement shifts the mean
frontal QRS axis rightward and towards a more vertical orientation,
reduces R-wave amplitude in leads I and aVL, and increases amplitude in
the inferior leads II, III and aVF. Consequently, the inferior leads
behave more like modified antero-inferior leads\cite{Papouchado1987}.
Sevilla and colleagues subsequently recommended that resting ECGs
recorded from exercise electrode sites not be considered standard
recordings\cite{Sevilla1989}. Later studies have similarly
recommended identifying such tracings as non-standard or torso-positioned.

\begin{figure}[t]
\centering
\begin{tikzpicture}[font=\sffamily]
\begin{axis}[
  scale only axis, width=4.1cm, height=1.5cm,
  xbar, bar width=8pt,
  xmin=0, xmax=62,
  xlabel={\sffamily\footnotesize Affected recordings (\%)},
  symbolic y coords={Inferior-MI criteria lost (Farrell), New abnormality in normal ECG (Jowett)},
  ytick=data,
  yticklabel style={font=\sffamily\scriptsize,align=right,text width=3.0cm},
  xtick={0,20,40,60},
  tick align=outside, tick style={black!40},
  nodes near coords, nodes near coords align={horizontal},
  every node near coord/.append style={font=\sffamily\scriptsize\bfseries,color=black},
  axis lines=left, axis line style={black!45},
  enlarge y limits=0.6,
]
\addplot[fill=accentred!80,draw=accentred!90] coordinates {
  (52,{Inferior-MI criteria lost (Farrell)})
  (36,{New abnormality in normal ECG (Jowett)})};
\end{axis}
\begin{scope}[yshift=-2.75cm]
\def\ux{0.36}
\draw[black!45] (-6*\ux,0) -- (10*\ux,0);
\foreach \t in {-5,0,5,10}{
  \draw[black!40] (\t*\ux,0) -- (\t*\ux,-0.07)
    node[below,font=\scriptsize,black!70]{\t};
}
\fill[accentamber!85,draw=accentamber] (0,0.08) rectangle (8*\ux,0.40);
\fill[accentteal!75,draw=accentteal] (0,0.08) rectangle (-5*\ux,0.40);
\node[font=\scriptsize,align=center,anchor=south,accentamber!55!black] at (4*\ux,0.44)
  {8 possible MIs\\ introduced};
\node[font=\scriptsize,align=center,anchor=south,accentteal!55!black] at (-2.5*\ux,0.44)
  {5 inferior MIs\\ lost};
\node[font=\footnotesize,black!75,align=center,text width=7cm,anchor=north] at (2*\ux,-0.45)
  {MI criteria altered by torso placement (count, Jowett cohort)};
\end{scope}
\end{tikzpicture}
\caption{Changes in infarction criteria with torso-relocated electrodes.
Top: Mason--Likar placement obscured inferior-MI criteria in 52\% of
recordings (13/25\cite{Farrell2008}), and torso placement of the limb
electrodes introduced abnormalities in 36\% of patients whose standard
ECGs were normal\cite{Jowett2005}.
Bottom: torso placement introduced eight possible infarctions and
obscured five inferior infarcts in the Jowett cohort\cite{Jowett2005}.
The systematic nature of these differences allows statistical
correction through reconstruction\cite{Man2008}.}
\label{fig:mldistortion}
\end{figure}
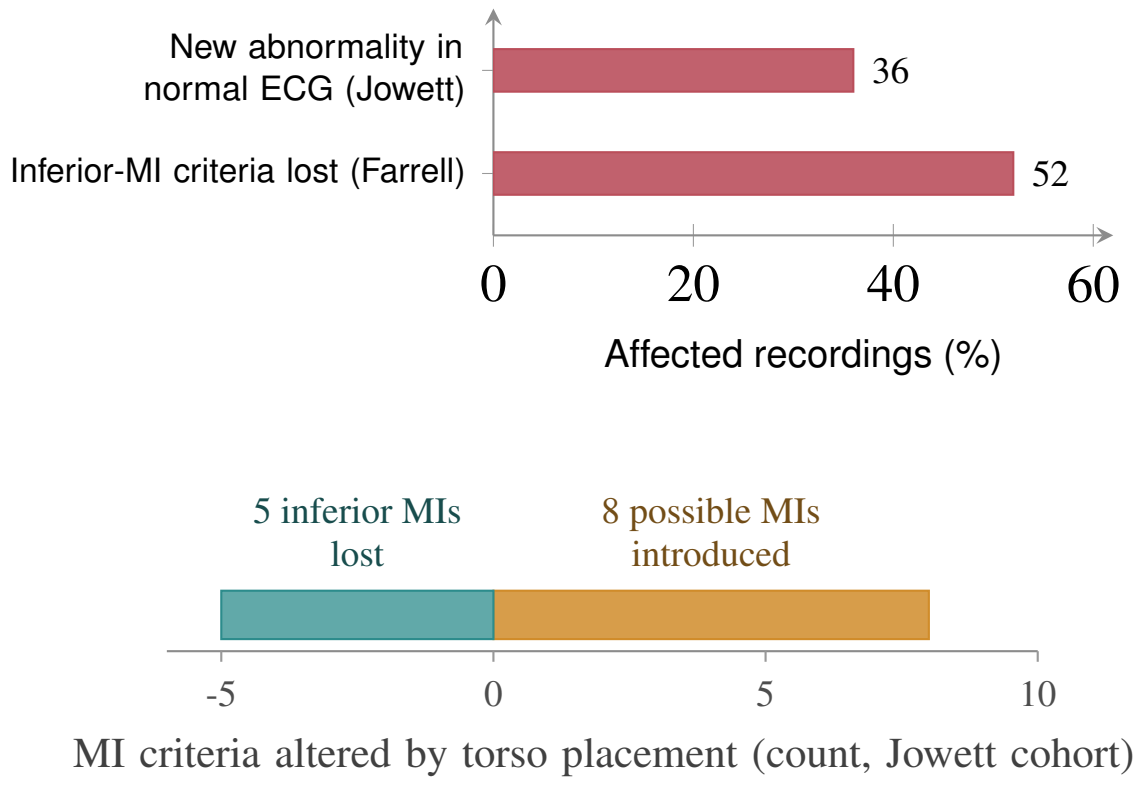

These changes can affect clinical interpretation. In 100 patients
undergoing routine electrocardiography, Jowett and colleagues reported
that torso placement of the limb electrodes introduced abnormalities in
36\% of those whose standard ECGs were normal. Among patients with
abnormal standard ECGs, it also introduced eight possible MI
classifications and obscured five inferior infarcts\cite{Jowett2005}. Farrell and colleagues
examined 150 subjects and found that more than half of the recordings
meeting inferior-MI criteria under standard placement no longer met those
criteria under Mason--Likar placement. They identified the relocation of
the left arm electrode towards the clavicle as the main
contributor\cite{Farrell2008} (Fig.~\ref{fig:mldistortion}). Electrode
relocation also affects conditions other than ischaemia. In patients with
outflow-tract ventricular arrhythmias, changes in limb and precordial QRS
morphology were sufficient to mislocalise the arrhythmia origin, with
implications for ablation planning\cite{Nishiuchi2015}.

The findings illustrate why morphological agreement cannot be assumed for
single-lead torso recordings when even the relocation of a complete
ten-electrode configuration changes diagnostic criteria. They also
suggest a potential means of correction, since the observed differences
are systematic rather than random. Using simultaneous recordings from 180
subjects, Man and colleagues applied $8\times8$ linear regression
matrices to Mason--Likar recordings to reconstruct the standard 12-lead
ECG, correcting erroneous frontal-axis interpretations and reducing the
underdiagnosis of inferior MI\cite{Man2008}. Patient-specific matrices
reconstructed the standard ECG more closely than a population-based
matrix, illustrating a trade-off that also applies to
other reconstruction methods: individual calibration can improve
fidelity but may reduce the convenience of the alternative system.

\section{Derived 12-lead systems and spatial reconstruction}
\label{sec:derived}

Whereas the Mason--Likar studies demonstrate the effects of changing
spatial sampling, derived ECG systems illustrate how some of this
information can be recovered when acquisition retains a
three-dimensional view of cardiac electrical activity. EASI records
three quasi-orthogonal bipolar leads (ES, AS and AI) from four torso
electrodes and uses fixed transformation coefficients to synthesise the
twelve standard leads\cite{Dower1988}. Unlike a single trans-thoracic
channel, it samples the cardiac dipole along three independent axes,
providing a vectorcardiographic basis for morphological reconstruction
within the limits of the single-dipole approximation.

Evidence for EASI covers a relatively broad range of diagnostic tasks.
In a study of 540 patients, Drew and colleagues reported agreement
between EASI-derived and conventional 12-lead interpretations of 100\%
for rhythm, 84--99\% for chamber enlargement, 95--99\% for bundle-branch
and fascicular blocks, 92--95\% for prior infarction and 100\% for ST
events of acute infarction. Agreement for ischaemic ST events was
89--95\%, and interval measurements differed little\cite{Drew1999}. The
12-lead comparator in that study was itself recorded with Mason--Likar
limb electrodes. In 203 patients assessed for
acute coronary syndromes, Wehr and colleagues found identical final
classifications in 87\% of cases, with a Cohen's \kappa~of
0.81\cite{Wehr2006}. Body-surface-potential-mapping studies also reported
comparable sensitivity and predictive value for coronary-territory
ischaemia using EASI-derived and conventional leads\cite{Horacek2001,Sejersten2007}.
EASI has also been found suitable for nurse-led ST-segment and J-point
monitoring in coronary care units\cite{Lancia2008,Lancia2016}. In a
prehospital study of 20 patients with chest pain, EASI-derived and
paramedic-acquired Mason--Likar ECGs differed from the standard ECG to a
statistically indistinguishable extent, and physicians' triage
decisions did not differ significantly between the two non-standard
recordings; the authors concluded that neither was equivalent to the
standard ECG for diagnosis\cite{Sejersten2006}. These findings support relative equivalence
to the torso-relocated configuration used in practice, rather than
absolute equivalence to the standard ECG.

Important differences nevertheless remain. The frontal-plane P, QRS and
T axes show greater variability than interval
measurements\cite{Drew1999}. The recommendation to use a consistent
acquisition method for serial ischaemia monitoring, rather than
alternating between EASI and conventional recordings, reflects this
limitation. A system can be suitable for longitudinal monitoring without
being directly interchangeable with the reference at each time point.
This distinction becomes increasingly relevant as spatial sampling is
reduced further.

Reconstruction from subsets of conventional leads follows a similar
pattern. Nelwan and colleagues reported correlations of $\geq0.932$ and
ST-segment differences within \SI{30}{\micro\volt} when one or two
precordial leads were omitted, with performance declining as additional
leads were removed\cite{Nelwan2004}. A subsequent
simultaneous comparison during balloon coronary occlusion found that
accuracy at peak ischaemia differed between methods: ST deviations from
patient-specific reconstruction stayed closest to the standard ECG,
whereas EASI-derived values differed significantly\cite{Nelwan2008}. In their review,
Tomašić and Trobec concluded that reduced-lead synthesis can provide
clinically acceptable accuracy, although its suitability depends on
whether the intended application is rhythm assessment, morphological
analysis or ischaemia detection\cite{Tomasic2014}. This task dependence
is an important qualification when interpreting claims of equivalence.

\section{Artificial intelligence in ECG reconstruction}
\label{sec:ai}

Deep learning offers an alternative to linear reconstruction by learning
relationships between recorded and unrecorded ECG leads. In one study,
a neural network trained on more than 600,000 clinical ECGs reconstructed
a full 12-lead recording from leads I, II and V3. Automated STEMI
detection achieved an area under the curve of 0.95 for both original and
reconstructed recordings, while cardiologist accuracy was
$81.4\pm5.0\%$ for reconstructed ECGs and $84.6\pm4.6\%$ for the
originals\cite{Mason2024}. Sensitivity tells a less favourable story than accuracy:
cardiologists identified 68.7\% of STEMI cases from the original ECG,
62.4\% from the three-lead reconstruction and 51.3\% from a two-lead
reconstruction, with specificity of 100\% in all three\cite{Mason2024}. A transformer-based model reconstructing
12-lead ECGs from Frank or EASI leads achieved 96\% diagnostic consensus
among three blinded cardiologists in 25 subjects\cite{Fu2024}. These findings suggest that learned
reconstruction could extend the morphological applications of
reduced-lead systems beyond those achievable with linear transformations.

Several limitations qualify this interpretation. Reconstructed leads are
inferred from statistical relationships between observed and unobserved
signals, rather than directly measured. As a result, models may be more
reliable for common morphologies than for rare or borderline
presentations, where a learned population prior could attenuate a genuine
abnormality. The lower cardiologist sensitivity for STEMI with reconstructed ECGs
is consistent with this possibility, although it does not establish its
cause\cite{Mason2024}. Clinical validation cohorts
also remain small in some studies, including the transformer study of 25
subjects\cite{Fu2024}. Moreover, reconstruction is often evaluated
using reference-quality input leads rather than the motion-affected
signals obtained from wearables. The effect of this difference between
training and real-world input distributions is not well
characterised in the included studies. Regulatory and medico-legal responsibility for the
interpretation of inferred leads also remains an open question. Thus, AI
reconstruction offers a promising approach to morphological assessment,
but its clinical suitability depends on validation with wearable-quality
inputs and a representative range of pathological morphologies.

Aggregate metrics such as mean correlation, area under the curve and
diagnostic consensus may conceal errors in uncommon clinical
presentations. For example, a population-level correlation of 0.95 can
coexist with poor reconstruction of a small subset of abnormal ECGs. The
STEMI study shows the effect: accuracy fell by about three percentage
points with three-lead reconstruction, whereas sensitivity fell by about
six, and by 17 with two-lead reconstruction\cite{Mason2024}.
Validation for diagnostic use should therefore report performance by
abnormality class and signal quality, explicitly evaluate pathologies
under-represented in training data, and assess whether the model can
identify unreliable or out-of-distribution predictions. The studies
reviewed here have not yet established these properties comprehensively.
Until such evidence is available, reconstructed leads should be
interpreted as estimates that may support clinical assessment rather than
as direct substitutes for independently recorded leads.

\begin{table*}[t]
\centering
\caption{Comparison of electrocardiographic acquisition strategies,
ordered broadly by decreasing spatial sampling. Strengths and limitations
are summarised relative to the standard 12-lead ECG.}
\label{tab:taxonomy}
\small
\setlength{\tabcolsep}{4pt}
\renewcommand{\arraystretch}{1.25}
\begin{threeparttable}
\begin{tabular}{@{}>{\raggedright\arraybackslash}p{2.5cm}
                >{\centering\arraybackslash}p{1.4cm}
                >{\centering\arraybackslash}p{1.8cm}
                >{\raggedright\arraybackslash}p{2.3cm}
                >{\raggedright\arraybackslash}p{3.5cm}
                >{\raggedright\arraybackslash}p{3.5cm}@{}}
\toprule
\rowcolor{lightgray}
\textbf{System} & \textbf{Electrodes\tnote{a}} & \textbf{Independent recorded leads\tnote{b}} &
\textbf{Derivation} & \textbf{Principal strength} & \textbf{Principal limitation} \\
\midrule
Standard 12-lead & 10 & 8 & None (reference) &
Full conventional lead set; reference comparator for ECG criteria &
Not ambulatory; operator- and posture-dependent \\
\addlinespace[1pt]
Mason--Likar 12-lead & 10 & 8 &
Direct (relocated) & Less motion artefact during exercise and ambulation &
Systematic axis and amplitude bias; alters MI criteria\cite{Jowett2005,Farrell2008} \\
\addlinespace[1pt]
\rowcolor{panelblue}
EASI (derived) & 5 & 3 &
Fixed linear transform & Three quasi-orthogonal leads; broad diagnostic agreement\cite{Drew1999,Wehr2006} &
Axis and T-wave variability; serial mixing discouraged \\
\addlinespace[1pt]
Reduced-lead reconstruction & 4--8 & 2--6\tnote{c} &
Linear, general or patient-specific & Tunable fidelity against footprint\cite{Nelwan2004} &
Degrades as leads are removed; task-dependent \\
\addlinespace[1pt]
\rowcolor{panelblue}
AI reconstruction from leads I, II and V3 & 5\tnote{d} & 3 &
Deep network & Automated STEMI detection close to the original\cite{Mason2024} &
Lower reader sensitivity than the original\cite{Mason2024}; small cohorts; not tested on wearable-quality input in the included studies \\
\addlinespace[1pt]
6-lead handheld (e.g.\ KardiaMobile 6L) & 3 contacts & 2 (frontal plane) &
Direct & Frontal-plane rhythm, intervals and axis\cite{Azram2021} &
No precordial leads, so precordial criteria cannot be applied directly \\
\addlinespace[1pt]
Single-lead patch, belt or watch & 2 & 1 &
Direct (one vector) & Unsupervised recording, continuous for patch and belt, on demand for watch &
One lead; morphological diagnosis not validated in the included studies \\
\bottomrule
\end{tabular}
\begin{tablenotes}\footnotesize
\item[a] Including the reference electrode where one is used.
\item[b] Algebraically independent recorded leads. The standard 12-lead
ECG has eight: two limb leads and six precordial leads, the other four
being linear combinations of the limb leads. This count is distinct from
the three components of the equivalent cardiac dipole that derived
systems aim to capture.
\item[c] Recording electrodes, not counting the reference, minus one;
the number depends on the configuration.
\item[d] Leads I, II and V3 need three limb electrodes and one precordial
electrode, plus a reference electrode in conventional recorders. Three
input leads are not three electrodes.
\end{tablenotes}
\end{threeparttable}
\end{table*}

\section{Wearable ECG: rhythm and morphological validation}
\label{sec:wearable}

Wearable ECG systems vary in regulatory classification and form factor,
including consumer and medical-grade devices worn on the wrist, used as
handheld recorders, or attached to the chest as patches or belts. A
smartwatch typically acquires an intermittent lead-I-equivalent signal
between the wrist and a contralateral finger. A six-lead handheld device
such as the KardiaMobile~6L derives frontal-plane leads from three skin
contacts, while an adhesive patch records a closely spaced bipolar vector
for days or weeks. Chest belts record a trans-thoracic vector continuously
and generally provide good electrode contact and motion tolerance.
Despite differences in signal quality and wearability, these systems
capture only one independent spatial vector, or two frontal-plane vectors
in the case of the six-lead handheld device.

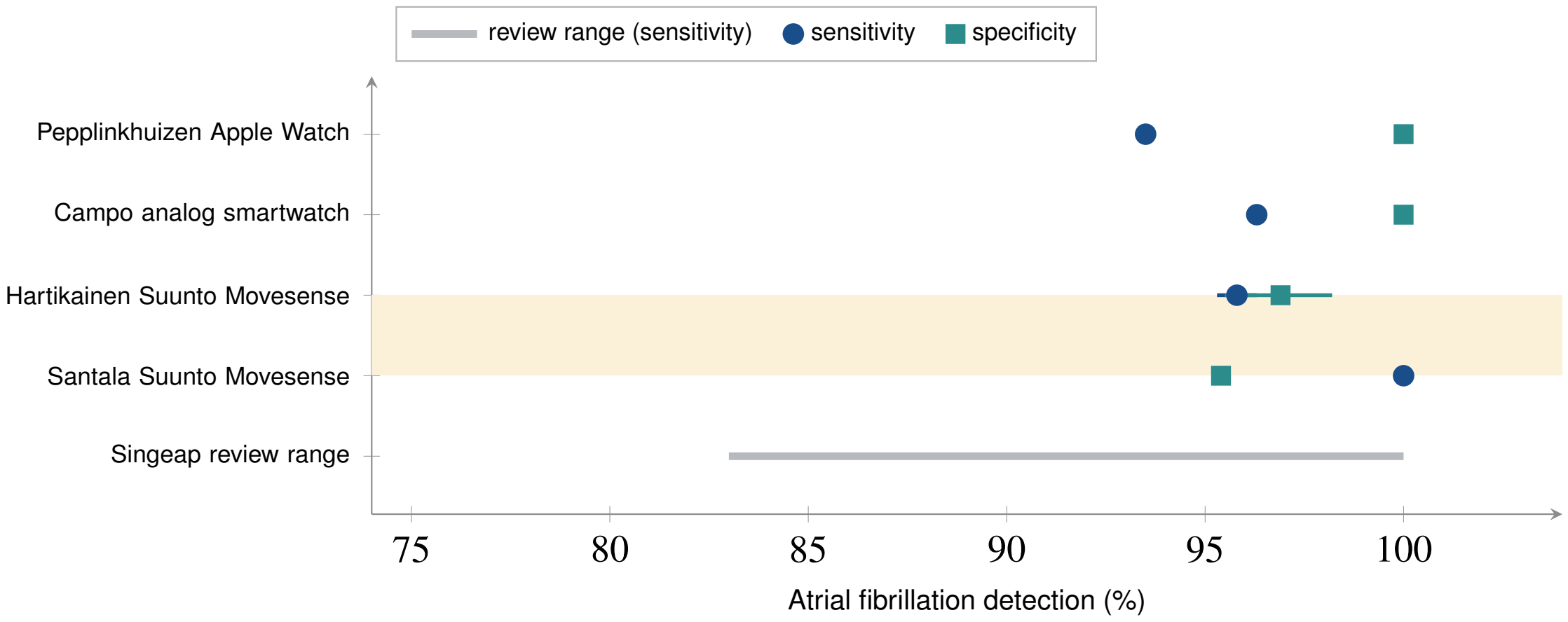
\begin{figure*}[t]
\centering
\resizebox{0.92\textwidth}{!}{%
\begin{tikzpicture}[font=\sffamily]
\begin{axis}[
  width=12.5cm, height=5.6cm,
  xmin=74, xmax=104,
  xtick={75,80,85,90,95,100},
  xlabel={\sffamily\footnotesize Atrial fibrillation detection (\%)},
  symbolic y coords={{Singeap review range},{Santala Suunto Movesense},{Hartikainen Suunto Movesense},{Campo analog smartwatch},{Pepplinkhuizen Apple Watch}},
  ytick={{Singeap review range},{Santala Suunto Movesense},{Hartikainen Suunto Movesense},{Campo analog smartwatch},{Pepplinkhuizen Apple Watch}},
  yticklabel style={font=\sffamily\scriptsize,align=right,text width=3.6cm},
  tick align=outside, tick style={black!40},
  axis lines=left, axis line style={black!45},
  enlarge y limits=0.18,
  clip=false,
  legend style={at={(0.02,1.16)},anchor=north west,legend columns=-1,
     /tikz/every even column/.append style={column sep=6pt},
     font=\sffamily\scriptsize,draw=black!30},
]
\fill[movesenseamber] (axis cs:74,{Hartikainen Suunto Movesense}) rectangle (axis cs:104,{Santala Suunto Movesense});
\addplot[draw=accentgray,line width=2pt,opacity=0.45] coordinates {(83,{Singeap review range}) (100,{Singeap review range})};
\addplot[only marks,mark=*,mark size=2.6pt,accentblue] coordinates {
  (93.5,{Pepplinkhuizen Apple Watch})
  (96.3,{Campo analog smartwatch})
  (95.8,{Hartikainen Suunto Movesense})
  (100,{Santala Suunto Movesense})
};
\addplot[draw=accentblue,line width=1pt] coordinates {(95.3,{Hartikainen Suunto Movesense}) (96.3,{Hartikainen Suunto Movesense})};
\addplot[only marks,mark=square*,mark size=2.4pt,accentteal] coordinates {
  (100,{Pepplinkhuizen Apple Watch})
  (100,{Campo analog smartwatch})
  (96.9,{Hartikainen Suunto Movesense})
  (95.4,{Santala Suunto Movesense})
};
\addplot[draw=accentteal,line width=1pt] coordinates {(95.5,{Hartikainen Suunto Movesense}) (98.2,{Hartikainen Suunto Movesense})};
\legend{review range (sensitivity),sensitivity,,specificity}
\end{axis}
\end{tikzpicture}%
}
\caption{AF-detection sensitivity (circles) and specificity (squares)
across representative wearable ECG systems. The grey bar shows the
range of sensitivities across the five studies in a 2025 systematic
review\cite{Singeap2025}; horizontal bars indicate reported study ranges
where available. The amber band identifies the Movesense-platform
studies\cite{Hartikainen2019,Santala2021}. Smartwatch estimates exclude
unclassified recordings\cite{Pepplinkhuizen2022,Campo2022}. The results
illustrate strong performance for AF detection, rather than evidence of
morphological equivalence.}
\label{fig:afforest}
\end{figure*}

Most wearable validation studies focus on AF detection against a
12-lead or Holter reference. In a recent systematic review of five studies of consumer wearables,
reported sensitivities ranged from 83 to 100\% and specificities from 79
to 100\%, with roughly 6--28\% of recordings
inconclusive\cite{Singeap2025}. In patients studied before and after electrical cardioversion, the
Apple Watch identified AF with 93.5\% sensitivity and 100\% specificity
($\kappa=0.94$) once unclassified recordings were
excluded\cite{Pepplinkhuizen2022}, while an analog smartwatch algorithm
achieved 96.3\% sensitivity and 100\% specificity when recordings
classified as noise or other rhythms were excluded\cite{Campo2022} (Fig.~\ref{fig:afforest}).
Single-lead patches have also shown strong AF agreement with Holter
recordings, with \kappa~values reaching 0.99\cite{Nault2019}. A systematic
review and meta-analysis of 15 studies found no significant difference
between ECG chest patches and photoplethysmographic smartwatches for AF
detection (pooled sensitivity 96.1\% versus 97.4\%; pooled specificity
97.5\% versus 96.6\%)\cite{Sibomana2025}.

These results establish strong performance for AF detection but do not
necessarily extend to other arrhythmias or morphological diagnoses. In
one study, the same device achieved a \kappa~of 0.99 for AF but only 0.51
for atrial flutter\cite{Nault2019}. The difference illustrates the
importance of atrial waveform visibility and lead orientation when
distinguishing rhythms. Studies have similarly reported limitations in
arrhythmias requiring P-wave assessment\cite{Kwon2021} and in
discriminating premature atrial from premature ventricular contractions
(PVCs) and characterising PVC morphology compared with multi-lead Holter
monitoring\cite{Nault2019}, although another patch study found PVC
counts similar to those of Holter monitoring\cite{Murali2020}. Cardiologist interpretation
of single-lead recordings has also been less accurate than interpretation
of standard 12-lead ECGs, even when the device algorithm performs
well\cite{Campo2022}. Six-lead handheld devices provide additional
frontal-plane information and agree well with the 12-lead ECG for rhythm,
intervals and axis, but agreement is weaker for ischaemic ST-segment
changes, left ventricular hypertrophy and limb-lead QRS amplitudes, which
the authors attributed in part to the absence of precordial
leads\cite{Azram2021}.

Evidence from closely spaced bipolar patches suggests that single-lead
systems can nevertheless reproduce features within the territory they
sample. In 30 supine subjects recorded simultaneously with a 12-lead Holter in
Mason--Likar configuration, Rajbhandary and colleagues found that the
patch signal most closely resembled leads I, II, V3 and V4, with P-wave
and QRS sensitivity and positive predictive value of at least 99.8\%
against lead II\cite{Rajbhandary2022}. The distinction is between the quality of an
individual lead and the spatial coverage of the recording. A well-placed
bipolar lead may faithfully represent a particular projection of cardiac
activity without capturing other projections. As the study was conducted by the device manufacturer, used a
torso-relocated reference and evaluated signal-quality endpoints rather
than diagnostic outcomes, further validation is needed to establish
clinical equivalence.

Smartwatch studies have gone further by moving the watch to different
body positions. With leads I, II, III, V1, V3 and V6 recorded in sequence
in 200 subjects, intervals and amplitudes were similar to those of the
12-lead ECG, except that R-wave amplitudes at the precordial positions
were larger on the watch\cite{vanderZande2023}. In 100 participants, 81
of them with acute myocardial infarction, nine sequentially recorded
smartwatch leads agreed with the standard ECG for ST-segment elevation
($\kappa=0.88$) and non-ST-elevation changes
($\kappa=0.85$)\cite{Spaccarotella2020}. The nine-lead recordings took
almost six minutes on average, depended on manual repositioning and
cardiologist reading, and yield Wilson-like rather than standard
precordial leads\cite{Spaccarotella2020,Bouzid2022}. 
A proof-of-concept study of 20 cases, 19 patients with cardiac conditions
and one healthy control, assembled 12 leads from sequential smartwatch
recordings. Health professionals who compared the frontal-plane tracings
rated their visual correlation with the conventional ECG at 81\% on
average\cite{BuelgaSuarez2026}. Such studies show what repositioned
multichannel recording can achieve, not what a fixed single vector
captures.

\section{The Movesense platform: a case study in the validation gap}
\label{sec:movesense}

The Movesense platform provides a useful case study of the difference
between rhythm and morphological validation. It was chosen for three
reasons: the authors use the sensor in their own research on wearable ECG
and artificial intelligence in health care, its firmware is open and
programmable, and they plan a validation study of its waveform morphology
against the 12-lead ECG. The authors collaborate with the manufacturer
without payment, as declared under Competing interests. It is a single-channel chest-belt sensor with programmable firmware,
sold in consumer and sports versions and as a medical-grade (CE class
IIa) device. The nine published studies identified in this review
(Table~\ref{tab:movesense}) address temporal and rhythm-related
endpoints, and only two of them report using the medical-grade
version\cite{Rogers2022a,Rogers2022b}.

For RR intervals and heart-rate variability (HRV), Movesense Medical
showed Pearson correlations of 0.95--1.0 against a twelve-channel
reference\cite{Rogers2022a}. Studies also reported advantages over a
textile-electrode vest\cite{Parak2021} and over another consumer chest
strap, with R-peak sensitivity of 99.7\% and precision of 99.6\% relative
to a three-lead criterion during high-intensity
exercise\cite{MartinGomez2024}.
For AF detection, the platform achieved 95.3--96.3\% sensitivity against
three-lead Holter monitoring in 220 patients\cite{Hartikainen2019}. In
159 patients, visual and automated AF classification achieved 100\% and
97.5\% patient-level accuracy, respectively\cite{Santala2021}. Readers
could interpret 79.24\% of total recording time and the algorithm could
interpret 80.42\%. Over the same 24-hour recordings, AF burden estimated
by the algorithm correlated above 0.99 with the Holter
reference\cite{Santala2021}. Programmable firmware has also enabled real-time
on-sensor arrhythmia triggering, evaluated using a simulator\cite{Martini2022}.

Extending on-sensor processing beyond rhythm detection to
continuous morphological analysis introduces additional computational
demands, particularly when multiple waveform features must be extracted
under strict latency and energy constraints. Earlier work on
reconfigurable computing highlighted the potential of hardware
parallelism and application-specific processing architectures to
accelerate computationally intensive workloads, while identifying memory
bandwidth and communication overhead as important performance
limitations\cite{Awad2009}. Future wearable ECG systems could investigate
whether such architectures enable real-time morphological analysis within
practical power budgets while preserving clinically relevant waveform
characteristics.

Other studies investigated HRV-derived respiratory-rate estimation\cite{Rogers2022b},
sleep-stage classification against polysomnography using a
Movesense-based device\cite{Pini2022}, and heart-rate and R-peak
detection in a moving vehicle\cite{SjorsDahlman2025}.

\begin{figure}[t]
\centering
\begin{tikzpicture}[font=\sffamily]
\def\bw{2.5}      
\def\gap{1.4}
\begin{scope}
  \draw[rounded corners=3pt,fill=accentgreen!12,draw=accentgreen!60,line width=0.8pt]
     (0,0) rectangle (\bw,5.2);
  \foreach \y/\t in {0.55/{RR / HRV},1.45/{Heart rate},2.35/{R-peak detection},3.25/{AF detection},4.15/{AF burden}}{
     \fill[accentgreen!75] (0.15,\y-0.2) rectangle (\bw-0.15,\y+0.2);
     \node[white,font=\sffamily\scriptsize\bfseries] at (\bw/2,\y) {\t};
  }
  \node[font=\sffamily\bfseries\small,accentgreen!50!black,align=center] at (\bw/2,5.55) {Temporal track\\ \scriptsize validated endpoints};
  \node[accentgreen!50!black,font=\sffamily\Large\bfseries] at (\bw/2,4.75) {\checkmark};
\end{scope}
\begin{scope}[xshift={(\bw+\gap)*1cm}]
  \draw[rounded corners=3pt,fill=accentgray!8,draw=accentgray!60,line width=0.8pt]
     (0,0) rectangle (\bw,5.2);
  \foreach \y/\t in {0.55/{P/QRS/T amplitudes},1.45/{Frontal QRS axis},2.35/{ST-segment fidelity},3.25/{Conduction blocks},4.15/{MI criteria}}{
     \draw[accentgray!70,dashed,line width=0.6pt] (0.15,\y-0.2) rectangle (\bw-0.15,\y+0.2);
     \node[accentgray!60!black,font=\sffamily\scriptsize] at (\bw/2,\y) {\t};
  }
  \node[font=\sffamily\bfseries\small,accentgray!50!black,align=center] at (\bw/2,5.55) {Spatial track\\ \scriptsize not compared in these studies};
  \node[accentgray!60!black,font=\sffamily\large\bfseries] at (\bw/2,4.78) {?};
\end{scope}
\draw[-{Latex[length=3mm]},accentblue,line width=1.4pt]
   (\bw+0.12,2.6) -- (\bw+\gap-0.12,2.6);
\node[accentblue,font=\sffamily\scriptsize\bfseries,align=center] at (\bw+\gap/2,3.15) {gap in the\\ included\\ studies};
\end{tikzpicture}
\caption{Temporal and morphological validation of the Movesense platform.
Evidence supports temporal endpoints (left), whereas full morphological
comparison against the standard 12-lead ECG has not been reported in the
studies reviewed (right). A simultaneous comparison in a clinical
cardiology population would help address this gap.}
\label{fig:tworacks}
\end{figure}
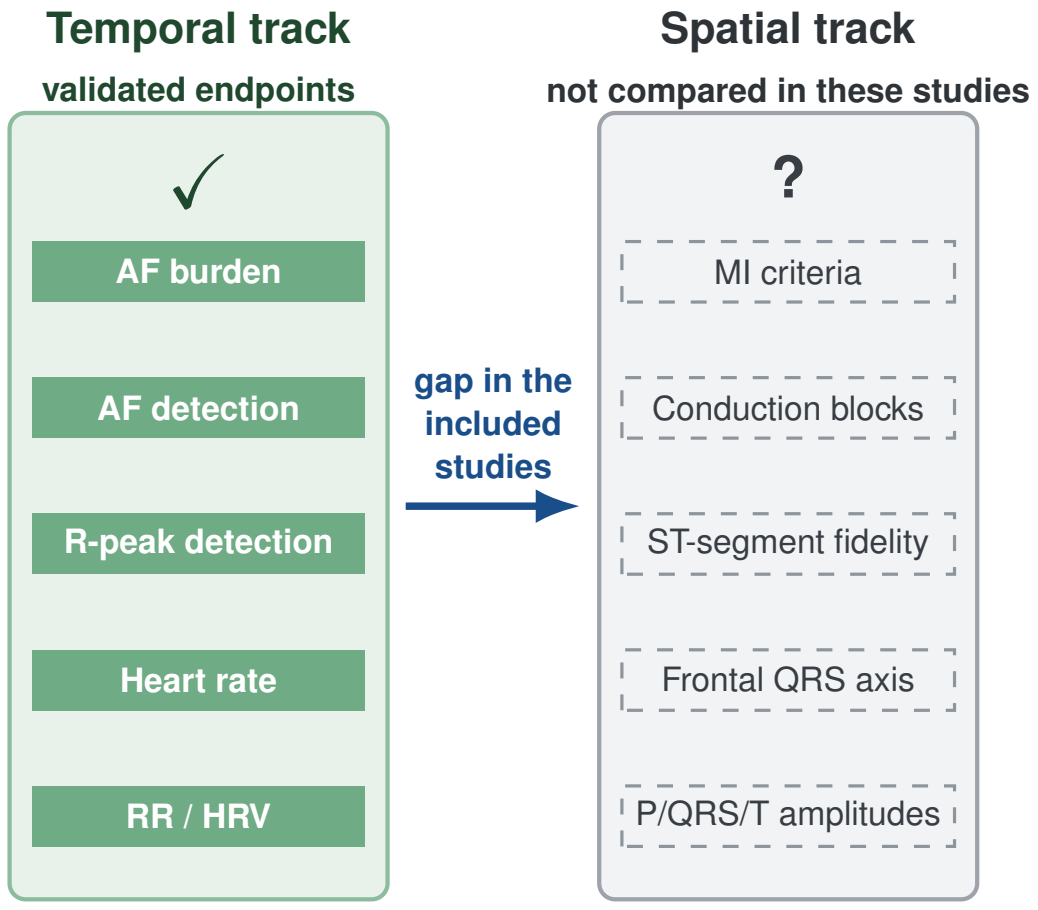

Although these studies address several applications, all evaluate
rhythm-related, temporal or derived endpoints. None compares full
waveform morphology, including P, Q, R, S and T amplitudes, frontal QRS
axis, ST-segment levels, conduction intervals or infarction criteria,
with a simultaneously acquired standard 12-lead ECG in a clinical
cardiology population (Fig.~\ref{fig:tworacks}). Notably, the study using a twelve-channel
reference evaluated only RR intervals and HRV rather than waveform
morphology\cite{Rogers2022a}. Given the evidence for electrode contact
and motion tolerance, chest-belt systems may be particularly suitable for
investigating the morphological fidelity of single-lead recordings\cite{Parak2021,MartinGomez2024,Delpire2026}.
The absence of such a comparison among the included studies represents an
important opportunity for further validation, both for Movesense and for wearable ECG systems more
broadly.

\begin{table*}[t]
\centering
\caption{Nine published studies using Movesense-platform sensors and
their endpoints. The studies assess temporal, rate-derived or
rhythm-related outcomes. None evaluates full waveform morphology against
a simultaneously recorded standard 12-lead ECG in a clinical population.
Endpoint type separates rhythm and timing endpoints (temporal) from
quantities derived from them (derived).}
\label{tab:movesense}
\small
\renewcommand{\arraystretch}{1.2}
\rowcolors{2}{movesenseamber}{movesenseamber}
\begin{threeparttable}
\begin{tabular}{@{}p{2.6cm} p{2.5cm} p{2.4cm} c p{3.3cm} p{2.2cm}@{}}
\toprule
\rowcolor{accentamber!35}
\textbf{Study (year)} & \textbf{Device} & \textbf{Reference} & \textbf{n} &
\textbf{Validated endpoint} & \textbf{Endpoint type} \\
\midrule
Hartikainen (2019)\cite{Hartikainen2019} & Suunto Movesense strap & 3-lead Holter & 220 & AF detection (sens 95--96\%) & Temporal \\
Santala (2021)\cite{Santala2021} & Suunto Movesense belt + AI & 3-lead Holter (24\,h) & 159 & AF detection, AF burden ($r>0.99$) & Temporal \\
Parak (2021)\cite{Parak2021} & Suunto Movesense, strap vs vest & 3-lead Holter & 25 & Heart-rate accuracy & Temporal \\
Martini (2022)\cite{Martini2022} & Movesense HR+ (RITMIA) & ECG simulator & sim. & On-sensor arrhythmia trigger & Temporal \\
Rogers (2022a)\cite{Rogers2022a} & Movesense Medical & 12-channel ECG\tnote{a} & 21 & RR / HRV indices & Temporal \\
Rogers (2022b)\cite{Rogers2022b} & Movesense Medical & Gas-exchange respiration & 21 & HRV-derived respiratory rate & Derived \\
Pini (2022)\cite{Pini2022} & Z3Pulse (Movesense-based) & Polysomnography & 52 & Sleep-stage classification & Derived \\
Mart\'in G\'omez (2024)\cite{MartinGomez2024} & Movesense HR+ & 3-lead criterion & 21 & R-peak detection (99.7\% sens) & Temporal \\
Sj\"ors Dahlman (2025)\cite{SjorsDahlman2025}\tnote{b} & Movesense strap & Lead-II gel ECG & N/R & Heart rate and R-peak detection in vehicle & Temporal \\
\midrule
\rowcolor{lightgray}
\multicolumn{6}{@{}l}{\footnotesize Unaddressed by all nine: P/QRS/T amplitudes \textbullet\ frontal QRS axis \textbullet\ ST-segment fidelity \textbullet\ conduction abnormalities \textbullet\ MI criteria \textbullet\ QT in patients} \\
\bottomrule
\end{tabular}
\begin{tablenotes}\footnotesize
\item[a] Although a twelve-channel reference was used, only RR and HRV
indices were extracted from it; waveform morphology was not compared.
\item[b] Conference paper summarising an in-vehicle sub-study in healthy
volunteers; participant numbers were not reported.
\end{tablenotes}
\end{threeparttable}
\end{table*}

\section{Agreement in cardiac interval measurements}

Cardiac intervals, including PR, QRS duration and QT, generally show
better agreement across lead configurations than amplitudes or axes.
In EASI studies, interval measurements exhibited relatively little
deviation from the conventional 12-lead ECG even when amplitudes and
axes differed\cite{Drew1999}.
Smartwatch studies reported a similar pattern, with differences in
waveform visibility being greatest for low-amplitude P and T waves and
smallest for the QRS complex\cite{Campo2022}. Because intervals are
measured as the time between identifiable fiducial points, they depend
less directly on spatial coverage than many morphological features.
However, reliable measurement still requires clear identification of
those points in the recorded lead.

The QT interval is of particular interest for wearable monitoring
because of its relevance to drug safety and channelopathy surveillance.
Both QRS onset and T-wave end are temporal features that can be identified
in a single lead, making QT monitoring a more accessible target than
infarct localisation. Nevertheless, the end of the T wave is a
low-amplitude feature that can be difficult to identify in the presence
of motion artefact. In addition, conventional QT measurement allows
selection of a suitable lead from the 12-lead ECG, whereas a fixed
single-lead device cannot select another projection when the T-wave
ending is indistinct. In a paediatric study of torso-relocated limb electrodes, QTc showed
no mean bias but limits of agreement of about $\pm40$~ms; false-positive
rates did not differ significantly, although the authors cautioned that
children near the upper limit of normal could be
misclassified\cite{Asztalos2024}. Clinical studies of wearable QT measurement show the same pattern. In 43
healthy volunteers, manually measured Apple Watch intervals differed from
lead I of a 12-lead ECG by a mean of about 5~ms for PR, 7~ms for QRS and
11~ms for QT\cite{Saghir2020}. In 317 patients, a smartwatch algorithm
returned an automated QTc in 177 (56\%); where it did, the bias
against manual 12-lead measurement was 6.6~ms but the limits of agreement
ran from $-59$ to 72~ms, and the authors judged that the algorithm needed
improvement before clinical use\cite{Mannhart2022}. A six-lead handheld
device agreed well with the 12-lead ECG for QT but less well for
QTc\cite{Azram2021}. QT assessment is therefore more readily
transferable than many morphological measurements, but agreement still
depends on lead selection and preservation of low-amplitude waveform
features.

\section{Signal quality, motion artefact and the conditions of validation}

The conditions under which validation is performed are as important as
the endpoints evaluated. Many comparative studies acquire recordings at
rest, in the supine position or on a stationary exercise bicycle,
although wearables are intended for unsupervised use during everyday
activities. Chest-belt systems with good skin contact can outperform
textile-electrode garments in beat-to-beat detection\cite{Parak2021},
and in recreational cyclists a single-lead chest strap yielded a higher
proportion of interpretable recordings during exercise than two adhesive
patches\cite{Delpire2026}. Nevertheless, motion artefact remains a major
challenge: in-vehicle recordings contained artefacts that were difficult
to filter\cite{SjorsDahlman2025}, and single-lead patches have been
reported to exhibit more noise than multi-lead Holter
recordings\cite{Kwon2021,Nault2019}.

The effects of noise differ according to the feature being assessed.
Rhythm detection can remain reliable when the prominent QRS complex is
clearly visible, even if smaller P-wave or ST-segment features are
distorted. Morphological agreement observed under controlled conditions
may therefore deteriorate during ordinary ambulatory use, even when
rhythm-detection performance remains high. Measures such as waveform
detectability\cite{Hartikainen2019,Rajbhandary2022} provide useful evidence of
signal fidelity and feature preservation, but do not independently
establish morphological or diagnostic agreement.

\section{Critical appraisal of the evidence base}
\label{sec:appraisal}

\begin{figure*}[t]
\centering
\resizebox{\textwidth}{!}{%
\begin{tikzpicture}[font=\sffamily,
  cell/.style={draw=white,line width=1pt},
  hlab/.style={font=\sffamily\scriptsize\bfseries,align=center},
  rlab/.style={font=\sffamily\scriptsize,anchor=east,align=right}]
\def\dx{2.02}\def\dy{0.62}
\def\cR{accentblue}\def\cH{accentgreen}\def\cQ{accentamber}\def\cN{midgray}\def\cX{accentred}
\foreach \col/\row/\clr in {
  0/0/\cR,1/0/\cR,2/0/\cR,3/0/\cR,4/0/\cR,5/0/\cR,6/0/\cR,
  0/1/\cN,1/1/\cQ,2/1/\cQ,3/1/\cN,4/1/\cQ,5/1/\cQ,6/1/\cQ,
  0/2/\cQ,1/2/\cQ,2/2/\cH,3/2/\cQ,4/2/\cQ,5/2/\cQ,6/2/\cQ,
  0/3/\cN,1/3/\cN,2/3/\cN,3/3/\cN,4/3/\cQ,5/3/\cN,6/3/\cN,
  0/4/\cN,1/4/\cN,2/4/\cN,3/4/\cN,4/4/\cQ,5/4/\cQ,6/4/\cN,
  0/5/\cH,1/5/\cQ,2/5/\cQ,3/5/\cH,4/5/\cQ,5/5/\cN,6/5/\cQ,
  0/6/\cH,1/6/\cQ,2/6/\cQ,3/6/\cQ,4/6/\cN,5/6/\cX,6/6/\cX,
  0/7/\cH,1/7/\cN,2/7/\cN,3/7/\cN,4/7/\cN,5/7/\cX,6/7/\cX,
  0/8/\cQ,1/8/\cQ,2/8/\cQ,3/8/\cN,4/8/\cN,5/8/\cX,6/8/\cX,
  0/9/\cQ,1/9/\cQ,2/9/\cQ,3/9/\cQ,4/9/\cQ,5/9/\cQ,6/9/\cQ}{
  \fill[\clr,cell] (\col*\dx,{(9-\row)*\dy}) rectangle ({(\col+1)*\dx},{(10-\row)*\dy});
}
\foreach \col/\txt in {0/{AF\\detection},1/{Other\\arrhythmia},2/{Intervals\\(PR, QRS, QT)},3/{Conduction\\(AV, BBB)},4/{ST /\\ischaemia},5/{MI criteria \&\\localisation},6/{Axis /\\chamber}}{
  \node[hlab] at ({(\col+0.5)*\dx},{10*\dy+0.42}) {\txt};
}
\foreach \row/\txt in {0/{Standard 12-lead (reference)},1/{Mason--Likar 12-lead},2/{EASI / derived},3/{Reduced-lead reconstruction},4/{AI reconstruction},5/{6-lead handheld},6/{Single-lead patch},7/{Single-lead chest belt},8/{Smartwatch, single lead},9/{Smartwatch, repositioned leads}}{
  \node[rlab] at (-0.12,{(9.5-\row)*\dy}) {\txt};
}
\begin{scope}[yshift=-0.75cm]
\foreach \i/\j/\clr/\txt in {0/0/\cR/{Reference},1/0/\cH/{High agreement reported},2/0/\cQ/{Qualified agreement},0/1/\cN/{No study identified in this Review},1/1/\cX/{Required leads not recorded}}{
  \fill[\clr] (\i*4.7,-\j*0.5) rectangle (\i*4.7+0.32,-\j*0.5+0.32);
  \node[anchor=west,font=\sffamily\scriptsize] at (\i*4.7+0.4,-\j*0.5+0.16) {\txt};
}
\end{scope}
\end{tikzpicture}%
}
\caption{Descriptive evidence map of reported agreement with a multi-lead
reference, by technology and task, for the studies cited in this Review.
It is not a formal assessment of clinical equivalence or of evidence
certainty. Cells were classed by fixed rules. High agreement reported: at
least one cited study of 100 or more participants or recordings compared
the system with a 12-lead or multi-lead reference for that task and
reported $\kappa$ above 0.80, or both sensitivity and specificity of at
least 90\%, or, for intervals, no meaningful difference in the
judgement of the source study, and no cited study documented a material
discrepancy. Overall percentage agreement does not meet this criterion on
its own. Qualified agreement: a comparison exists but involved fewer
than 100 participants, fell below those thresholds, reported overall
agreement alone, documented a systematic discrepancy or holds only under
a stated restriction, such as repositioning a watch between leads. Required
leads not recorded: the standard criteria for the task need leads that
the system neither records nor reconstructs. The thresholds are
descriptive conventions, not criteria of clinical acceptability, and each
row reflects the devices tested in the cited studies.
Table~\ref{tab:evidence} lists the studies behind each green or amber
cell. For reconstruction methods, rhythm and intervals are read from the
recorded input leads, and none of the included studies reported these
tasks separately on reconstructed leads.}
\label{fig:evidencemap}
\end{figure*}
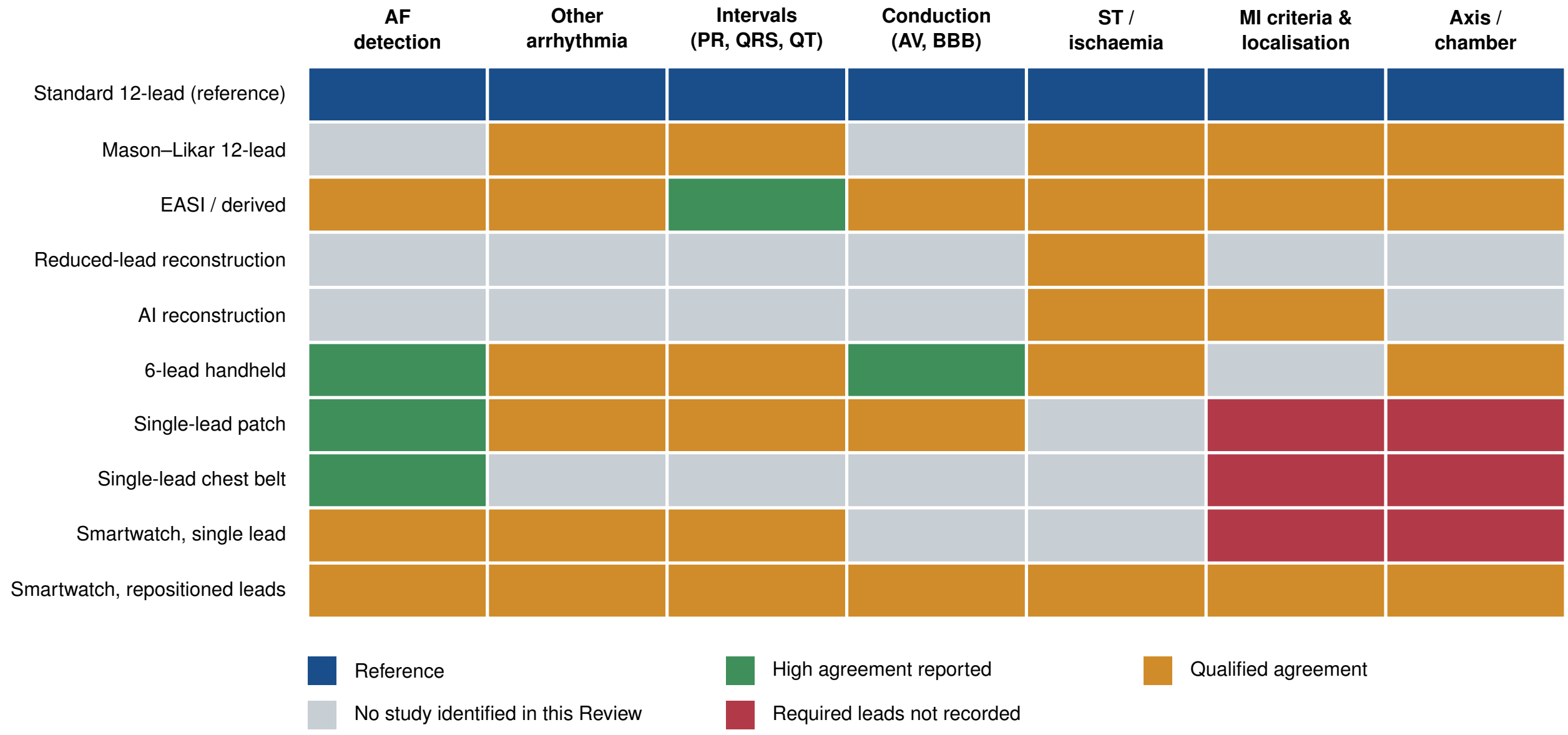


Several methodological limitations recur across the evidence base. The
most prominent is the concentration of validation studies on AF
detection, which has produced a substantial but relatively narrow body
of evidence. Accuracy for one rhythm classification task cannot be
assumed to extend to other diagnostic tasks. Reference systems also
vary considerably, from standard 12-lead ECGs and three-lead Holter
monitors to lead-II gel electrodes and rhythm simulators. Agreement with
one reference does not establish agreement with another, particularly
when their spatial coverage differs.

Study populations present a further limitation. Many investigations
include small or highly selected cohorts, such as healthy volunteers,
athletes and post-cardioversion patients, or use simulator inputs. These
settings provide limited opportunities to assess uncommon pathological
morphologies. Some deep-learning reconstruction studies have also
included only a few dozen clinical subjects\cite{Fu2024}.
Non-simultaneous comparisons introduce another source of uncertainty
because physiological variation can be difficult to distinguish from
lead-system differences. Finally, several studies were conducted by device manufacturers or
disclose commercial interests in the devices or algorithms being
evaluated\cite{Hartikainen2019,Campo2022,Rajbhandary2022,Murali2020,Parak2021},
which, alongside the predominance of positive findings, warrants caution
when interpreting the literature as a whole.

Taken together, these limitations indicate that the evidence is strongest
for temporal assessment and comparatively sparse for morphology.
Fig.~\ref{fig:evidencemap} summarises this by technology and task,
Table~\ref{tab:evidence} lists the studies behind each cell, and
Table~\ref{tab:extraction} in Appendix~\ref{app:extraction} gives their
design and results.

The map is descriptive. It records what the cited studies reported and is
not a formal assessment of clinical equivalence or of the certainty of
evidence. Its thresholds are conventions chosen to make the
classification reproducible. A $\kappa$ above 0.80 is the band
conventionally labelled almost perfect agreement\cite{LandisKoch1977}.
The 90\% level must be met by both sensitivity and specificity. It is a round
figure without a clinical derivation, and the cut-off of 100 participants
or recordings only separates pilot-scale cohorts from larger ones.
Overall percentage agreement does not count on its own, because it can be
high when a finding is uncommon. The EASI cells for conduction and
infarction criteria are therefore classed as qualified, although overall
agreement was 92 to 99\%\cite{Drew1999}. None
of these thresholds establishes clinical acceptability, which depends on the
condition and the intended use: a sensitivity of 90\% may suit screening
but not the exclusion of a life-threatening diagnosis. For intervals the
map relies on the judgement of the source study, because no common limit
of clinical relevance was applied. The cells also combine studies with
different comparators, populations and endpoints. Each row reflects the
particular devices tested and should not be generalised to every device
of that type. The class ``no study identified'' depends on the
completeness of the search described in Section~\ref{sec:methods}.

Systematic reviews and meta-analyses of AF
detection\cite{Singeap2025,Sibomana2025} improve
the precision of estimates for that particular endpoint, but cannot
resolve the absence of morphological validation among the included
studies. Establishing broader
diagnostic equivalence requires studies designed to assess those
additional outcomes directly.

\begin{table*}[!t]
\centering
\caption{Studies underlying the evidence map
(Fig.~\ref{fig:evidencemap}). H, high agreement reported; Q, qualified
agreement. Cells without an entry are classed as no study identified or
required leads not recorded. Devices are named where the result is
specific to one. Table~\ref{tab:extraction} gives the design of each study.}
\label{tab:evidence}
\footnotesize
\setlength{\tabcolsep}{4pt}
\renewcommand{\arraystretch}{1.12}
\begin{tabular}{@{}>{\raggedright\arraybackslash}p{2.7cm}
                >{\raggedright\arraybackslash}p{2.6cm}
                c
                >{\raggedright\arraybackslash}p{9.3cm}@{}}
\toprule
\rowcolor{lightgray}
\textbf{System} & \textbf{Task} & \textbf{Class} & \textbf{Supporting studies and reported result} \\
\midrule
Mason--Likar 12-lead & Other arrhythmia & Q & Outflow-tract PVC morphology altered, with lead I polarity reversed in 18 of 53 patients\cite{Nishiuchi2015} \\
 & Intervals & Q & PR and QRS agreed; QTc limits of agreement about $\pm40$~ms in 185 children, consecutive recordings\cite{Asztalos2024} \\
 & ST / ischaemia & Q & Precordial ST deviations tended to be mimicked in lead III ($n=150$)\cite{Farrell2008}; not judged equivalent for diagnosis in 20 patients with chest pain\cite{Sejersten2006} \\
 & MI criteria & Q & Eight possible infarcts introduced and five inferior infarcts lost with a related torso placement ($n=100$)\cite{Jowett2005}; inferior-MI criteria lost in 13 of 25 recordings\cite{Farrell2008}; underdiagnosis reduced by reconstruction ($n=180$)\cite{Man2008} \\
 & Axis / chamber & Q & Rightward, more vertical QRS axis\cite{Papouchado1987,Jowett2005,Farrell2008}; mean shift 17.8\degree{} in children\cite{Asztalos2024} \\
\addlinespace[2pt]
EASI / derived & AF and other arrhythmia & Q & Rhythm agreement 100\% overall ($n=540$); not reported for AF or other arrhythmias separately\cite{Drew1999} \\
 & Intervals & H & Mean PR 171 and 169~ms, QRS 112 and 113~ms and QT 415 and 415~ms with standard and EASI leads ($n=540$); the 1~ms QRS difference was judged not clinically significant\cite{Drew1999} \\
 & Conduction & Q & Overall agreement alone reported ($n=540$): bundle-branch blocks 95\% and 97\%, fascicular blocks 97\% and 99\%\cite{Drew1999} \\
 & ST / ischaemia & Q & 89\% for spontaneous ischaemia, 95\% for angioplasty-induced ischaemia and 100\% for acute infarction (238 ST events)\cite{Drew1999}; identical diagnosis in 87\%, $\kappa=0.81$ ($n=203$)\cite{Wehr2006}; ST deviation differed at peak occlusion (44 procedures)\cite{Nelwan2008}; not judged equivalent for diagnosis in 20 patients with chest pain\cite{Sejersten2006} \\
 & MI criteria & Q & Overall agreement alone reported ($n=540$): prior anterior infarction 95\%, prior inferior infarction 92\%\cite{Drew1999} \\
 & Axis / chamber & Q & Chamber enlargement 84--99\%; axes more variable than intervals\cite{Drew1999} \\
\addlinespace[2pt]
Reduced-lead reconstruction & ST / ischaemia & Q & ST difference within \SI{30}{\micro\volt} with one or two precordial leads removed, worse with more (234 recordings)\cite{Nelwan2004}; patient-specific coefficients closest during occlusion\cite{Nelwan2008} \\
AI reconstruction & ST / ischaemia and MI criteria & Q & Cardiologist STEMI sensitivity 62.4\% with reconstructed against 68.7\% with original ECGs, specificity 100\% with both (238 ECGs, three readers)\cite{Mason2024} \\
\addlinespace[2pt]
6-lead handheld (Kardia 6L) & AF & H & $\kappa=0.986$ ($n=1015$)\cite{Azram2021} \\
 & Other arrhythmia & Q & Atrial flutter $\kappa=0.917$, but ectopy $\kappa=0.666$ and sinus rhythm $\kappa=0.779$\cite{Azram2021} \\
 & Intervals & Q & PR, QRS and QT agreed; QTc agreed less well\cite{Azram2021} \\
 & Conduction & H & AV block $\kappa=1.000$; intraventricular conduction delay $\kappa=0.970$\cite{Azram2021} \\
 & ST / ischaemia & Q & ST elevation $\kappa=0.421$; ST depression $\kappa=0.340$\cite{Azram2021} \\
 & Axis / chamber & Q & Small mean axis difference; left ventricular hypertrophy $\kappa=0.678$\cite{Azram2021} \\
\addlinespace[2pt]
Single-lead patch & AF & H & $\kappa=0.99$ against simultaneous Holter (Cardiostat, 212 recordings)\cite{Nault2019} \\
 & Other arrhythmia & Q & Atrial flutter $\kappa=0.51$ (Cardiostat)\cite{Nault2019}; small cohorts (mobiCARE, $n=29$; SmartCardia, $n=40$)\cite{Kwon2021,Murali2020} \\
 & Intervals & Q & Wave onsets, offsets and PR, QRS and QT intervals against a Mason--Likar 12-lead Holter ($n=30$)\cite{Rajbhandary2022} \\
 & Conduction & Q & Pauses and AV block identified equally by patch and Holter (SmartCardia, $n=40$)\cite{Murali2020} \\
Single-lead chest belt & AF & H & Suunto Movesense only: sensitivity 95.3--96.3\%, specificity 95.5--98.2\% ($n=220$)\cite{Hartikainen2019}; sensitivity 100\%, specificity 95.4\% ($n=159$)\cite{Santala2021} \\
\addlinespace[2pt]
Smartwatch, single lead & AF & Q & Apple Watch: sensitivity 93.5\%, specificity 100\% after excluding unclassified recordings ($n=74$)\cite{Pepplinkhuizen2022}. Withings ScanWatch: 96.3\% and 100\% after excluding noise and other rhythms, 77\% and 96.5\% with all recordings ($n=262$)\cite{Campo2022}. 6--28\% of recordings inconclusive across five studies\cite{Singeap2025} \\
 & Other arrhythmia & Q & Other arrhythmias correctly classified in 23 of 45 patients\cite{Campo2022} \\
 & Intervals & Q & Mean differences of 5 to 11~ms in 43 healthy volunteers\cite{Saghir2020}; automated QTc in 56\% of 317 patients, limits of agreement $-59$ to 72~ms\cite{Mannhart2022} \\
Smartwatch, repositioned leads & AF and other arrhythmia & Q & Diagnoses judged consistent in 86.8\% of ratings for four cases of AF or flutter\cite{BuelgaSuarez2026} \\
 & Intervals & Q & Durations described as similar across six sequential leads, with mean absolute offsets up to 32~ms for PR, 26~ms for QRS and 35~ms for QT ($n=200$)\cite{vanderZande2023} \\
 & Conduction & Q & Diagnoses judged consistent in 84.4\% of ratings for eight cases with AV or bundle-branch block\cite{BuelgaSuarez2026} \\
 & ST / ischaemia and MI localisation & Q & $\kappa=0.85$--0.88 for ST changes and 0.66 for their localisation; nine leads recorded one at a time by moving the watch ($n=100$)\cite{Spaccarotella2020} \\
 & Axis / chamber & Q & Axis agreement rated at 95.4\% by health professionals in 20 cases\cite{BuelgaSuarez2026} \\
\bottomrule
\end{tabular}
\end{table*}

\section{Regulatory, translational and clinical implications}

Regulatory indications broadly reflect the available evidence. Consumer
ECG features have generally been cleared for AF notification rather
than comprehensive diagnostic interpretation, and large pragmatic
smartwatch screening studies have assessed the detection of possible AF
rather than waveform morphology\cite{Perez2019}. These
restricted indications are consistent with the evidence, although a
normal-appearing single-lead tracing may still be misinterpreted by
patients or clinicians as excluding conditions that the recording cannot
adequately assess. The recommendation to label non-standard
Mason--Likar recordings explicitly\cite{Sevilla1989,Jowett2005} is
therefore relevant to contemporary wearable ECGs. Reports should identify
the lead configuration and communicate its diagnostic limitations.

Continuous rhythm surveillance remains an important clinical application
for medical-grade chest belts and patches. AF screening, burden
quantification, investigation of palpitations and post-ablation
monitoring benefit from prolonged recording, which an intermittent
12-lead ECG cannot provide\cite{Santala2021}. Extending wearable systems
to morphological assessment may be possible through EASI-type derivation
when five electrodes are acceptable, or AI reconstruction when fewer
leads are available. Both approaches require validation under realistic
wearable acquisition conditions and across pathological morphologies,
rather than only on clean reference-quality signals.

Clinical usability also influences how these technologies can be
integrated into care. Patient-operated acquisition without a technician
or fixed posture makes wearable ECGs useful for capturing intermittent
events that may be missed by conventional recordings\cite{Santala2021,Campo2022}.
However, the lack of spatial context increases the importance of
appropriate interpretation. A normal single-lead trace should not be used
to exclude pathology beyond the validated capabilities of the device.
Improvements in usability should therefore be accompanied by clear
interpretive safeguards.

Within a digital-health workflow, wearable recordings could support
continuous rhythm surveillance and algorithmic triage, with findings
prompting further assessment using a standard 12-lead ECG or an
appropriately validated multi-lead reconstruction\cite{Mason2024,Singeap2025}.
In this model, the wearable does not need to replace the reference ECG.
Instead, it provides a means of identifying events that warrant further
investigation. Such a division of roles makes use of the temporal
coverage of wearable monitoring while retaining multi-lead assessment
for conditions that require spatial information.

\section{Knowledge gaps and future research priorities}

The distinction between temporal and spatial equivalence identifies
several priorities for future research. While wearable systems have
been evaluated extensively for rhythm-related endpoints, the included
studies offer much less evidence on waveform morphology and the clinical
consequences of differences from the standard 12-lead ECG.

\subsection{Simultaneous morphology comparison}
No study identified in this review compares the full morphological
content of a single-channel chest-belt or patch recording with a
simultaneously acquired standard 12-lead ECG in a clinical cardiology
population\cite{Rogers2022a,Santala2021}. The closest example compared a
patch with a simultaneous Mason--Likar 12-lead Holter in 30 supine
subjects and reported signal-quality rather than diagnostic
endpoints\cite{Rajbhandary2022}. A 2026 pilot study recorded a
single-lead chest band simultaneously with a multi-lead exercise ECG in
18 healthy men, but analysed RR intervals and heart rate and did not
compare waveform morphology\cite{Barletta2026}. Smartwatch
studies have compared amplitudes and ST-segment changes with the 12-lead
ECG, but only by repositioning the watch between
leads\cite{vanderZande2023,Spaccarotella2020}. Recording ten
electrodes does not settle the matter either: a wearable ten-electrode
platform compared sequentially with a clinical electrocardiograph in 30
adults without cardiovascular disease agreed closely for intervals but
less well for T-wave amplitude in V2 to V4, and its authors concluded
that the two systems should not be considered morphologically
interchangeable\cite{Alimbayeva2026}. A dedicated study could assess P,
Q, R, S and T amplitudes, PR, QRS and QT intervals, and ST-segment levels
for comparable lead projections. The frontal-plane axis cannot be
determined from one fixed lead without further assumptions, so it is an
estimation problem and should not be treated as an agreement endpoint. Relevant methods
already exist in the literature, including simultaneous paired designs
used for Mason--Likar comparisons\cite{Man2008},
Bland--Altman agreement analyses used for HRV\cite{Rogers2022a}, and
diagnostic-concordance endpoints used for EASI\cite{Drew1999,Wehr2006}.
Combining these methods would help determine which features and clinical
interpretations can be preserved by single-lead wearable acquisition.

\subsection{Agreement for arrhythmias other than AF}
Agreement for arrhythmias that depend on P-wave morphology or multiple
spatial vectors remains less well characterised than AF detection.
Examples include atrial flutter, for which single-lead concordance can
be considerably lower than AF concordance\cite{Nault2019}, PVC
morphology and origin, and conduction abnormalities such as bundle-branch
and fascicular blocks\cite{Drew1999}. Systematic comparisons using
beat-level classifications and multi-lead references would complement
the binary AF-detection endpoints that dominate the literature\cite{Kwon2021,Murali2020}.

\subsection{Bland--Altman agreement in pathological hearts}
Existing agreement analyses have often involved
healthy volunteers or athletes\cite{Rogers2022a,MartinGomez2024}.
Findings from these populations may not generalise to patients with
previous infarction, heart failure, hypertrophy or paced rhythms, where
abnormal electrical activity may affect agreement between configurations.
Bland--Altman limits of agreement for QT, QRS duration, amplitudes and
ST-segment levels in such populations would help establish the clinical
relevance of observed measurement differences.

\subsection{Real-world ambulatory conditions}
Many comparisons relevant to morphology have been performed with
participants supine or on an exercise bicycle\cite{Rajbhandary2022,Rogers2022a}.
Everyday monitoring introduces movement, postural changes and variation
in skin--electrode contact over prolonged periods, all of which can
interfere with low-amplitude features. Future studies should evaluate
morphological fidelity under realistic ambulatory conditions and report
both artefact burden and the proportion of recordings that cannot be
interpreted reliably\cite{SjorsDahlman2025}.

\subsection{Patient-level concordance and clinical impact}
Most reported performance metrics are aggregated across participants.
Patient-level diagnostic concordance would establish whether individual
patients receive the same clinical classification from wearable and
standard recordings. The downstream consequences of discordance also
require investigation, including missed ischaemia and false or missed
infarction criteria of the kind observed with torso placement of the limb
electrodes\cite{Jowett2005,Farrell2008}. These outcomes are important for
assessing whether alternative devices can support specific clinical
workflows without compromising care.

\subsection{Under-studied populations}
Paediatric, post-cardiac-surgical and intensive-care populations are
under-represented in the included validation studies. Available paediatric evidence
indicates that torso relocation of the limb electrodes in a full
ten-electrode montage shifts the QRS axis, alters wave amplitudes and
widens QTc limits of agreement. This could lead to misclassification of
children near the upper limits of normal, although false-positive rates
did not differ significantly in healthy children\cite{Asztalos2024}.
Single-lead systems require population-specific evaluation rather than
extrapolation from adult AF-detection studies.

\begin{keypoints}
The research priorities are simultaneous wearable-versus-12-lead
comparison of morphology and diagnostic concordance in a clinical
cardiology cohort, beat-level agreement for non-AF arrhythmias and
conduction disorders, Bland--Altman agreement for intervals, amplitudes
and ST levels in pathological hearts, and validation in realistic
ambulatory conditions with explicit reporting of uninterpretable
recordings.
\end{keypoints}

\section{Conclusions}

Six decades of validation studies indicate that the clinical value of
alternative ECG systems depends on the information required for a given
diagnostic task. Temporal agreement for rhythm and spatial agreement for
morphology are distinct properties, and validation of one does not
establish the other. This distinction provides a consistent basis for
interpreting the evidence across modified-lead, derived, reconstructed
and wearable ECG systems.

The evidence is particularly strong for rhythm monitoring. Single-lead
wearables, including chest-belt sensors on the Movesense platform,
detect AF and quantify its burden with performance that
approaches or matches multi-lead references in the populations
studied\cite{Hartikainen2019,Santala2021,Pepplinkhuizen2022,Campo2022}.
Their prolonged recording duration provides additional opportunities to
capture intermittent arrhythmias, supporting applications such as AF
screening, investigation of palpitations, burden quantification and
post-ablation surveillance. Regulatory indications focused on rhythm
notification are consistent with this evidence.

The evidence for morphological equivalence is more limited. A single
recorded vector does not directly capture the eight independent leads
of the standard 12-lead ECG\cite{Nault2019}. Studies of torso-relocated
limb electrodes show that changing the position of even a full ten-electrode montage
can introduce or obscure infarction criteria\cite{Jowett2005,Farrell2008},
underscoring the importance of lead geometry. Derived systems such as
EASI retain a three-dimensional vectorcardiographic basis\cite{Drew1999,Wehr2006},
while AI reconstruction from two or three leads offers a means of
estimating additional projections\cite{Mason2024,Fu2024}.
Both approaches offer potential for broader morphological assessment,
provided their performance is established using realistic input signals
and representative pathological morphologies.

Wearable single-lead ECGs should therefore be understood as valuable
complements to conventional electrocardiography, rather than general
replacements for it. Their established role is in rhythm surveillance,
while a normal single-lead recording cannot be interpreted as equivalent
to a normal 12-lead ECG for morphology-dependent diagnoses. Further
progress will require simultaneous comparisons of waveform features,
diagnostic interpretations and clinical outcomes in representative
patient populations. By focusing on these unresolved questions rather
than repeatedly validating established rhythm endpoints, future research
can better define the appropriate clinical role of wearable ECG systems.

\section*{Data availability}
\addcontentsline{toc}{section}{Data availability}
\small
This review synthesises previously published data. The data extracted from
28 studies are given in Table~\ref{tab:extraction}
(Appendix~\ref{app:extraction}), and the main features of the nine
Movesense studies in Table~\ref{tab:movesense}; two studies appear in
both. Data from the other cited studies were not tabulated and are
available from the original publications.

\section*{Author contributions}
CA and MA conceived the study. CA conducted the main literature review,
collected and analysed the study data, produced the figures and tables,
and drafted the manuscript. MA supervised the work, contributed to the
conceptual framework and literature review, and critically revised the manuscript. Both authors
approved the submitted version and agree to be accountable for the
content of the work.

\section*{Funding}
This work received no specific grant from any funding agency in the
public, commercial or not-for-profit sectors.

\section*{Competing interests}
The authors collaborate with Movesense Ltd (Vantaa, Finland), the
manufacturer of the Movesense sensor, and have received no payment from
it. The company has provided sensors for other studies by the authors. It
gave no support for this Review and had no role in study selection,
interpretation, writing or the decision to post. The authors use the
sensor in their own research and plan a validation study of it.

\bibliographystyle{unsrtnat}
\bibliography{references}

\clearpage
\onecolumn
\appendix
\renewcommand{\thetable}{A\arabic{table}}
\setcounter{table}{0}
\begin{landscape}
\normalsize
\section{Extracted study data}
\label{app:extraction}

\footnotesize
\setlength{\tabcolsep}{4pt}
\renewcommand{\arraystretch}{1.04}
\setlength{\LTleft}{0pt}
\setlength{\LTright}{\fill}
\begin{longtable}{@{}L{2.5cm}L{2.9cm}L{3.4cm}L{3.5cm}L{7.7cm}L{3.5cm}@{}}
\caption{Design and reported results of the 26 primary studies that support
the evidence map (Fig.~\ref{fig:evidencemap} and Table~\ref{tab:evidence})
and of two further studies discussed in the text. Rows marked ``abstract
only'' were extracted from the published abstract, and the full text was not
consulted. All other rows were extracted from the full text, except that
for Nelwan 2004 the matching chapter of the first author's thesis was read
with the abstract. \NA{}, not
available: the abstract does not state the item. Items missing from a full
text are described as not reported. CI, confidence interval; LoA, 95\%
limits of agreement; ICC, intraclass correlation coefficient; PVC, premature
ventricular contraction. The systematic review cited in
Table~\ref{tab:evidence}\cite{Singeap2025} is not tabulated. No meta-analysis
was attempted, because comparators, populations and endpoints differ between
studies.}
\label{tab:extraction}\\
\toprule
\rowcolor{lightgray}
\textbf{Study} & \textbf{Population and sample} & \textbf{Index system and electrodes} &
\textbf{Reference; conditions; timing} & \textbf{Reported agreement} &
\textbf{Limitations and interests} \\
\midrule
\endfirsthead
\multicolumn{6}{@{}l}{\small\sffamily Table~\thetable{} (continued)}\\[2pt]
\toprule
\rowcolor{lightgray}
\textbf{Study} & \textbf{Population and sample} & \textbf{Index system and electrodes} &
\textbf{Reference; conditions; timing} & \textbf{Reported agreement} &
\textbf{Limitations and interests} \\
\midrule
\endhead
\midrule
\multicolumn{6}{r@{}}{\itshape continued on next page}\\
\endfoot
\bottomrule
\endlastfoot

\grp{Torso-relocated limb electrodes (ten electrodes)}
Papouchado 1987\cite{Papouchado1987}\absonly & Sample \NA &
Mason--Likar exercise lead system &
Standard 12-lead ECG; timing \NA &
Mean QRS axis shifted rightward. R-wave amplitude lower in leads I and aVL and higher in II, III and aVF. Inferior leads behave as modified antero-inferior leads: their R-wave amplitudes correlate closely with those of the antero-lateral chest leads &
Numerical differences \NA \\
Jowett 2005\cite{Jowett2005}\absonly & 100 patients having routine electrocardiography &
Limb electrodes on the torso (modified Takuma positions) &
Standard 12-lead ECG; two recordings per patient, one of each type; interval \NA &
Important abnormalities in 36\% of patients whose standard ECG was normal. Among abnormal standard ECGs, eight possible infarcts appeared and five inferior infarcts disappeared. Twelve further patients had important T-wave or axis changes. QRS axis more vertical and rightward &
Agreement statistics and CIs \NA \\
Farrell 2008\cite{Farrell2008}\absonly & 150 subjects with a broad range of diseases &
Mason--Likar and Lund placements, and an asymmetric placement, from 16-lead recordings &
Standard limb placement; timing \NA &
P, QRS and T axes shifted rightward on average and became more vertical. R-wave amplitude fell in lead I. Lateral and posterior precordial ST deviations tended to be mimicked in lead III. Inferior-MI criteria lost in 13 of 25 recordings &
Numerical axis and amplitude differences \NA \\
Man 2008\cite{Man2008}\absonly & 180 subjects &
Mason--Likar 12-lead ECG, reconstructed to standard with general and individual $8\times8$ matrices &
Standard 12-lead ECG; simultaneous &
Both matrix types reversed the underdiagnosis of inferior MI and the erroneous frontal-axis statements caused by Mason--Likar placement. Individual matrices gave lower root-mean-square differences &
Numerical error values \NA \\
Nishiuchi 2015\cite{Nishiuchi2015} & 53 consecutive patients with outflow-tract PVCs &
Mason--Likar 12-lead ECG &
Standard 12-lead ECG; supine; sequential, immediately after the standard ECG &
Negative deflections in leads I and aVL larger with Mason--Likar placement ($P<0.001$). Lead I polarity reversed in 18 patients. Most localisation criteria were less specific, so the origin of the arrhythmia could be mislocalised &
Not simultaneous; single arrhythmia type \\
Asztalos 2024\cite{Asztalos2024} & 185 healthy children aged 5 to 18 years &
Limb electrodes on the torso, 12-lead ECG &
Standard 12-lead ECG; rest; consecutive, within two minutes &
QRS axis shifted by $17.8\pm15.9$\textdegree. QTc difference $-0.85\pm20.3$~ms, LoA about $\pm40$~ms. PR difference $-2.4\pm6.4$~ms; QRS duration $1.4\pm3.7$~ms. Average false-positive rate 1.0\% (95\% CI 0.7 to 1.4) with limb and 0.9\% (0.6 to 1.3) with torso placement &
Not simultaneous; healthy children only \\
Sejersten 2006\cite{Sejersten2006}\absonly & 20 patients with chest pain, prehospital &
Paramedic-applied Mason--Likar 12-lead ECG and EASI-derived 12-lead ECG &
Standard 12-lead ECG at hospital arrival; timing \NA &
Waveform differences from the standard ECG were similar for the two methods ($P=0.62$). Change in triage decision did not differ significantly ($P=0.27$). Authors: neither should be considered equivalent to the standard ECG for diagnosis &
Small sample \\
\addlinespace[3pt]
\grp{Derived and reconstructed 12-lead systems}
Drew 1999\cite{Drew1999} & 540 patients; 426 with continuous ST monitoring, of whom 138 had 238 ST events &
EASI, five electrodes, derived 12 leads &
12-lead ECG with Mason--Likar limb electrodes; continuous monitoring; simultaneous. Echocardiography and troponin as independent standards where possible &
Overall agreement: rhythm 100\%; chamber enlargement 84 to 99\%; right and left bundle-branch block 95\% and 97\%; anterior and posterior fascicular block 97\% and 99\%; prior anterior and inferior infarction 95\% and 92\%; acute infarction 100\% (26 events); angioplasty-induced ischaemia 95\% (62 events); spontaneous transient ischaemia 89\% (150 events). Mean PR 171 and 169~ms, QRS 112 and 113~ms, QT 415 and 415~ms with standard and EASI leads. More variation in P, QRS and T axes &
Rhythm reported overall, not for AF; $\kappa$ values and CIs not reported; few positive findings for some diagnoses \\
Wehr 2006\cite{Wehr2006}\absonly & 203 patients with chest pain, assessed for acute coronary syndrome &
EASI, five electrodes, derived 12 leads &
Conventional 12-lead ECG; on admission and 4 to 8 hours later; whether simultaneous \NA &
Identical final classification in 87\% (95\% CI 82 to 91), $\kappa=0.81$. ST-elevation MI against the conventional ECG: sensitivity 93\% (86 to 97), specificity 94\% (89 to 97). For myocardial injury both methods had sensitivity 91\% (85 to 96) and specificity 59\% (48 to 69) &
Limitations \NA \\
Nelwan 2004\cite{Nelwan2004}\newline(abstract and thesis chapter) & 234 24-hour recordings from patients with ischaemic chest pain, split into training and test sets &
Reduced lead sets with precordial leads removed; general and patient-specific reconstruction &
Recorded 12-lead ECG of the same recording; simultaneous by design &
General reconstruction with one or two precordial leads removed: correlation at least 0.932, average ST difference at most 30~\textmu V, overall agreement under an ischaemia decision rule at least 94.9\%. Patient-specific reconstruction with up to four removed: at least 0.967, at most 26~\textmu V and at least 95.7\%. General reconstruction less satisfactory with more leads missing &
Reference-quality input leads; intervals and P waves not assessed \\
Nelwan 2008\cite{Nelwan2008}\absonly & 44 percutaneous coronary interventions &
EASI, and general and patient-specific reconstruction from a lead subset &
Standard 12-lead ECG; rest and balloon occlusion; simultaneous &
Summed ST difference at peak occlusion: EASI 163~\textmu V (CI 90 to 236, $P<0.001$); general 46~\textmu V (2 to 91, $P=0.40$); patient-specific 16~\textmu V (3 to 30, $P=0.15$) &
Baseline differences \NA \\
Mason 2024\cite{Mason2024} & Reader study: 238 ECGs, 119 with STEMI, read by three cardiologists &
Neural-network reconstruction of 12 leads from leads I, II and V3, and from leads I and II &
Original 12-lead ECG of the same recording &
Cardiologist sensitivity for STEMI: original $68.7\pm8.5$\%, three-lead reconstruction $62.4\pm8.8$\%, two-lead $51.3\pm9.0$\%. Specificity 100\% for all. Accuracy $84.6\pm4.6$\%, $81.4\pm5.0$\% and $75.5\pm5.5$\% &
Input leads taken from clinical 12-lead recordings, not from a wearable \\
\addlinespace[3pt]
\grp{Six-lead handheld recorder}
Azram 2021\cite{Azram2021} & 1,015 cardiac inpatients and outpatients &
Six-lead handheld ECG (Kardia 6L), three contacts, limb leads only &
12-lead ECG; rest; sequential, generally within a minute &
$\kappa$: AF 0.986; atrial flutter 0.917; second- or third-degree AV block 1.000; intraventricular conduction delay 0.970; ectopy 0.666; sinus rhythm 0.779; ST elevation 0.421; ST depression 0.340; left ventricular hypertrophy 0.678. Bias (limits): PR 0.8~ms ($-22.8$ to 24.3); QRS 0.3~ms ($-16.3$ to 16.9); longest QT 11.8~ms ($-28.8$ to 52.3); longest QTc 5.7~ms ($-47.4$ to 58.9); QRS axis 4.2\textdegree{} ($-39.1$ to 47.6) &
No precordial leads; not simultaneous \\
\addlinespace[3pt]
\grp{Single-lead adhesive patches and monitors}
Nault 2019\cite{Nault2019}\absonly & 212 monitorings; AF diagnosed in 73 patients &
Cardiostat single-lead monitor, two electrodes in a lead I-like position &
24-hour Holter; ambulatory; simultaneous &
AF $\kappa=0.99$; atrial flutter $\kappa=0.51$. Noise hindered analysis in 8.5\% of patch and 3.8\% of Holter recordings. Holter better at separating atrial from ventricular premature beats and describing PVC morphology &
CIs \NA \\
Kwon 2021\cite{Kwon2021} & 29 patients analysed of 30 enrolled, none with AF &
mobiCARE-MC100 single-lead patch, two electrodes &
Three-lead Holter; 24 hours; simultaneous &
ICC: total QRS 0.991; ventricular ectopic beats 1.000; supraventricular ectopic beats 0.987. Noise 0.04\% against 0.01\% ($P=0.024$). Diagnoses concordant in all 29 &
Small sample; P waves not always recognisable; subgroups such as flutter and AV block not validated \\
Murali 2020\cite{Murali2020} & 40 patients referred for ambulatory monitoring &
SmartCardia single-lead patch &
Three-channel Holter; 24 hours; simultaneous &
No significant difference in detection of supraventricular or ventricular arrhythmias, except trigeminy, which only the patch detected ($P<0.01$). Pauses and AV block identified equally, in three patients. PVC counts similar (2,858 and 3,086) &
Small sample; three authors are board members of the manufacturer \\
Rajbhandary 2022\cite{Rajbhandary2022} & 30 subjects, supine, one-minute segments &
Single-lead adhesive patch &
12-lead recorder with Mason--Likar placement; rest; simultaneous &
P-wave and QRS detection against lead II: sensitivity and positive predictive value at least 99.8\%. T-wave detection against V3 and V4: at least 99.9\%. Mean timing errors of wave onsets, offsets and intervals within two samples at 125~Hz. Signal closest to leads I, II, V3 and V4 &
Supine one-minute segments only; reference not a standard-placement ECG; authors employed by the manufacturer \\
\addlinespace[3pt]
\grp{Single-lead chest belts}
Hartikainen 2019\cite{Hartikainen2019}\absonly & 220 patients: 107 AF, 111 sinus rhythm, 2 inconclusive &
Suunto Movesense chest strap, single channel &
Three-lead Holter; simultaneous according to the trial registration &
Two algorithms on chest-strap ECG: sensitivity 95.3\% and 96.3\%, specificity 95.5\% and 98.2\%. On Holter: 93.5\% and 97.2\%, 98.2\% and 95.5\%. Two readers reported P waves in 93.7\% and 94.6\% of chest-strap and 98.2\% and 95.5\% of Holter recordings &
CIs \NA; commercial interests disclosed \\
Santala 2021\cite{Santala2021} & 159 emergency-department patients: 73 AF, 86 sinus rhythm &
Suunto Movesense belt, single channel &
Three-lead Holter; 24 hours; simultaneous &
Patient-level accuracy. Visual reading: sensitivity, specificity and accuracy 100\%. Automated algorithm: sensitivity 100\%, specificity 95.4\%, accuracy 97.5\%. Interpretable time 79.24\% visual and 80.42\% automated. AF-burden correlation above 0.99 &
About a fifth of recording time could not be interpreted; accuracy was assessed only on time interpretable in both the belt and the Holter recording \\
Barletta 2026\cite{Barletta2026} & 18 healthy men analysed of 21 enrolled &
Chest band with two dry textile electrodes, lead I-like signal &
Multi-lead exercise ECG system; supine rest and graded cycle exercise; simultaneous &
RR interval, beat to beat (27,151 pairs): bias 4.9~ms, LoA $-131.5$ to 141.4~ms. Mean heart-rate difference $-2.6$~beats per minute ($P=0.009$) &
Waveform morphology not compared; small, young, male, healthy sample; some authors linked to the distributor \\
\addlinespace[3pt]
\grp{Smartwatches, single lead}
Pepplinkhuizen 2022\cite{Pepplinkhuizen2022} & 74 patients before and after electrical cardioversion; 129 recordings &
Apple Watch Series 6, lead I &
Physician-read 12-lead ECG; sequential, watch immediately after &
Unclassified recordings excluded: sensitivity 93.5\%, specificity 100\%, $\kappa=0.94$. Unclassified counted as false: 66.2\%, 73.4\%, $\kappa=0.53$. Of first recordings, 27.9\% could not be classified &
CIs not reported; high AF prevalence; single centre \\
Campo 2022\cite{Campo2022} & 262 cardiology patients analysed of 283 enrolled &
Withings ScanWatch, lead I-like &
12-lead ECG read by three cardiologists; simultaneous &
Noise and other rhythms excluded: sensitivity 0.963 (lower 95\% bound 0.894), specificity 1.000 (0.967). All categories: 0.77 (0.675) and 0.965 (0.912). Noise 6.9\%. Other arrhythmias correctly classified in 23 of 45. Cardiologist accuracy 0.785 on single-lead and 0.92 on 12-lead recordings &
Study supported by the manufacturer; five authors are its employees \\
Saghir 2020\cite{Saghir2020} & 43 healthy volunteers &
Apple Watch, lead I, intervals measured by hand &
Lead I of a 12-lead ECG; rest; sequential, typically within 60~s &
Mean differences: PR $5.4\pm17$~ms; QRS $-6.9\pm14.8$~ms; QT $-11.3\pm22.9$~ms; heart rate $1.2\pm4.3$ beats per minute &
Healthy volunteers only; not simultaneous \\
Mannhart 2022\cite{Mannhart2022} & 317 patients &
Withings ScanWatch, automated QTc &
Manual QTc on 12-lead ECG; sequential, about 63~s apart &
Automated QTc returned in 177 (56\%). Bias 6.6~ms, LoA $-59$ to 72~ms. Difference below 15~ms in 38\% and above 30~ms in 29\% &
No automated value in 44\%; authors call for algorithm improvement \\
\addlinespace[3pt]
\grp{Smartwatches, repositioned to record several leads}
van der Zande 2023\cite{vanderZande2023} & 200 subjects, 133 with cardiac disease &
Apple Watch, leads I, II, III, V1, V3 and V6 recorded one after another &
Standard 12-lead ECG; rest; sequential &
Durations and amplitudes described as similar, except larger R waves on the watch in V1, V3 and V6 (0.094, 0.149 and 0.129~mV). Mean absolute offsets up to 32~ms (PR), 26~ms (QRS) and 35~ms (QT) &
Not simultaneous; manual repositioning; 6.7\% of tracings rejected for low quality \\
Spaccarotella 2020\cite{Spaccarotella2020} & 100 participants: 54 STEMI, 27 NSTEMI, 19 controls &
Apple Watch Series 4, nine leads (I, II, III, V1 to V6) recorded one after another &
Standard 12-lead ECG; called simultaneous in the abstract, although the watch leads were sequential &
$\kappa$: normal ECG 0.90; ST elevation 0.88; non-ST-elevation changes 0.85; localisation of ST changes 0.66. ST elevation: sensitivity 93\%, specificity 95\%. Non-ST-elevation changes: 94\% and 92\%. Mean recording time 5.8 minutes &
Manual repositioning; cardiologist reading; no aVR, aVL or aVF \\
Buelga Su\'arez 2026\cite{BuelgaSuarez2026} & 20 cases: 19 patients with cardiac conditions and 1 healthy control &
Apple Watch Series 9, 12 leads assembled by software from sequential recordings &
Conventional 12-lead ECG; watch leads sequential &
Frontal-plane tracings rated by 85 health professionals: mean visual correlation 81.1\%, axis agreement 95.4\%, diagnostic concordance 79.4\%. Diagnoses judged consistent in 86.8\% of ratings for four cases of AF or flutter and 84.4\% for eight with AV or bundle-branch block. Mean differences, conventional minus watch: PR $-4.6$~ms, QRS $-12.0$~ms, QT $-19.2$~ms &
Proof of concept; agreement judged by eye; LoA not reported \\
\addlinespace[3pt]
\grp{Wearable ten-electrode platform}
Alimbayeva 2026\cite{Alimbayeva2026} & 30 adults without known cardiovascular disease &
Wearable platform, ten electrodes, 12 leads computed &
Clinical 12-lead electrocardiograph; rest; sequential, electrodes repositioned &
Bias (LoA): PR $-0.7$~ms ($-17.1$ to 15.6); QRS 0.9~ms ($-5.9$ to 7.7); QT $-0.7$~ms ($-25.8$ to 24.4); QTc $-3.3$~ms ($-23.2$ to 16.6). R-wave amplitude ICC 0.772 to 0.991. T-wave amplitude ICC 0.446 to 0.513 in V2 to V4. Authors: not morphologically interchangeable &
Not simultaneous; no patients with disease; rest only \\
\end{longtable}
\end{landscape}

\end{document}